\documentclass[
twocolumn,
superscriptaddress,
secnumarabic,aps,
prb, longbibliography,
floatfix]{revtex4-2}
\usepackage{amsfonts,amssymb}
\usepackage[utf8]{inputenc}
\usepackage[english]{babel}
\usepackage{graphicx}
\usepackage{mathtools}
\usepackage{textcomp}
\usepackage[colorlinks,urlcolor=blue]{hyperref}
\usepackage{natbib}

\usepackage{amsmath}
\usepackage{natbib}
\usepackage{hyperref}
\usepackage{amscd,latexsym}
\usepackage{mathrsfs}
\usepackage{graphicx}
\usepackage{epstopdf}
\usepackage{cancel}
\usepackage{amsfonts}
\usepackage{exscale}
\usepackage{dcolumn}
\usepackage{bm}
\usepackage{color}
\usepackage{lmodern}
\usepackage[T2A,T1]{fontenc}
\usepackage{verbatim}
\usepackage{float}
\usepackage{footnote}
\usepackage{esint}
\usepackage{mathtools}
\usepackage[caption=false]{subfig}
\usepackage{centernot}

\begin{document}

\title{Anisotropy of upper critical field and conductivity in basal plane of
twinned FeSe single crystals.}
\author{P.D. Grigoriev}
\affiliation{L. D. Landau Institute for Theoretical Physics, 142432
	Chernogolovka, Russia} 
\affiliation{National University of Science and Technology ``MISIS'', Moscow 119049,
	Russia} \email[E-mail: ]{ grigorev@itp.ac.ru}
	\author{A.V Sadakov}
\email[E-mail: ]{ andrey.sadakov@gmail.com}
\affiliation{P.N. Lebedev Physical Institute, RAS, 119991, Moscow, Russia}
\author{A.S. Usoltsev}
\affiliation{P.N. Lebedev Physical Institute, RAS, 119991, Moscow, Russia}
\author{D. A. Chareev}
\affiliation{Korzhinskii Institute of Experimental Mineralogy RAS, Chernogolovka, 142432, Russia}
\affiliation{Vernadsky Institute of Geochemistry and Analytical Chemistry RAS, Moscow, 119991, Russia}
\author{A.N. Vasiliev}
\affiliation{National University of Science and Technology ``MISIS'', Moscow 119049,
	Russia}
\affiliation{Faculty of Physics, M.V. Lomonosov Moscow State University, Moscow 119991, Russia}
\author{V.P. Martovitskii}
\affiliation{P.N. Lebedev Physical Institute, RAS, 119991, Moscow, Russia}

\date{\today }

\begin{abstract}
The in-plane anisotropy of superconducting properties often provides valuable information about the microscopic electronic structure. In high-Tc superconductors it may indicate the pairing mechanisms and underlying ground state. Here we present a comprehensive experimental and theoretical study of anisotropic superconducting and electronic properties of high quality FeSe single crystals. The observed angular behavior of upper critical field $H_{c2}$ in basal plane at temperatures close to $T_c$ clearly shows a strong tetragonal in-plane anisotropy. It is not simply explained by nematic order of FeSe, resulting to orthorhombic anisotropy and only a two-fold symmetry of order parameter. In terms of Ginzburg-Landau theory we analyze possible scenarios of tetragonal anisotropy in twinned FeSe crystals at ambient pressure, including the anisotropy of order parameter, of electronic dispersion, of spatial inhomogeneity, etc. We estimate the values and shapes of corresponding angular dependence of $H_{c2} (\phi )$ for all these effects. The anisotropy of electronic dispersion and of order parameter in nematic FeSe domains do not explain the observed $H_{c2}$ anisotropy, as they give its insufficient value and wrong shape: they predict rounded maxima of $H_{c2} (\phi )$ in contrast to the observed sharp cusps of $H_{c2} (\phi )$. We show, that the observed  $H_{c2} (\phi )$ dependence in FeSe is explained by spatial inhomogeneity in form of orthogonal nematic domains of width comparable to magnetic penetration depth. This inhomogeneous domain structure agrees with various STM measurements.   
\end{abstract}

\maketitle

\section{Introduction}

Electronic nematic order in layered superconductors is a remarkable phenomenon that has attracted significant attention from researchers in both theoretical and experimental condensed matter physics. This phenomenon manifests as a breaking of rotational symmetry within the crystal lattice, rendering the a- and b-axis directions in the planes inequivalent. Consequently, the crystal forms twinned domains rotated relative to each other by a specific angle, separated by very narrow regions known as twin boundaries. Among iron-based superconductors \cite{paglione2010high,stewart2011superconductivity,fernandes2014iron}, FeSe is one of the simplest and most intensively studied systems \cite{hsu2008superconductivity}. Its nematic transition at \(T_n \approx 90\) K is not accompanied by magnetic order, providing a rare opportunity to disentangle nematicity and magnetism \cite{bohmer2015origin,zhou2020singular}. FeSe also exhibits orbital-selective Cooper pairing \cite{sprau2017discovery}, BCS-BEC crossover behavior \cite{kasahara2014field}, and unusual multiband effects that cannot be reconciled with a simple two-band approximation \cite{bristow2023multiband}.

Such nematic ordering results in highly anisotropic electronic properties within the crystal. These properties are observable, for instance, in nuclear magnetic resonance (NMR) experiments \cite{bohmer2015origin,zhou2020singular}, polarized-light optical studies \cite{occhialini2023spontaneous,chinotti2017optical} and ARPES \cite{zhang2012symmetry}. In FeSe, detwinned ARPES and transport experiments have quantified the in-plane anisotropy of the electronic dispersion and Fermi velocity \cite{CondAnisFeSePRL2016,watson2015electronic,Bartlett2021}, while recent laser-PEEM measurements have visualized the spatial extent of electronic nematic domains \cite{kageyama2024coherence}. In the superconducting state, it leads to a substantial anisotropy of the upper critical field $H_{c2}$, which has been discovered in numerous material families, including iron-based superconductors \cite{yu2021observation}, kagome superconductors \cite{xiang2021twofold}, bismuth selenides \cite{kostylev2020uniaxial}, and even magic-angle twisted bilayer graphene \cite{cao2021nematicity}. It is important to emphasize, however, that the anisotropy of $H_{c2}$ within the basal plane is a highly complex phenomenon. Contributions arise from the nematicity itself, the anisotropy of the superconducting gap parameter $\Delta (\phi )$, and the anisotropy of the Fermi velocity $v_F(\phi )$. In multiband systems such as FeSe, additional contributions can arise from interband coupling and from the band that dominates $H_{c2}$ \cite{ZhitomirskyPRB2004,GurevichReview2007}. Precisely due to this complex nature, the theoretical description of experimentally observed angular dependencies of the upper critical field $H_{c2}(\phi)$ presents a formidable and currently unresolved challenge. For example, studies \cite{pan2016rotational,venderbos2016identification,kostylev2020uniaxial} attempting to describe $H_{c2}(\phi)$ employed simple Ginzburg-Landau models accounting only for carrier effective mass anisotropy, completely neglecting the contribution of nematic twin boundaries. Moreover, STM and transport measurements in FeSe have shown that superconductivity is suppressed at twin boundaries, and vortices preferentially accumulate there \cite{FeSeTBPRL2012,FeSeTBPRB2015,FeSeTBSciRep2017,FeSeTBNatComm2021,terashima2022transport}. Recent theoretical work has studied the vortex–domain wall interaction within a Ginzburg-Landau approach \cite{severino2024ginzburg}, and a large intrinsic superconducting diode effect has been demonstrated in FeSe due to vortices interacting with nematic twin boundaries \cite{hinlopen2026programmable}. This makes the twin-boundary network an essential ingredient for any quantitative description of the in-plane $H_{c2}$ anisotropy.

In this work, we present a thorough experimental-theoretical investigation of the anisotropy of the upper critical field within the basal plane of a FeSe single crystal, a nematic superconductor. We have endeavored to account for all major contributions to the anisotropic behavior of $H_{c2}$ -- namely, the contributions from anisotropic Fermi velocity, the order parameter, and twin boundaries. We demonstrate that neglecting the contribution of twin boundaries and considering only the anisotropy of the order parameter and Fermi velocity fails to satisfactorily describe the sharp, cusp-like features of $H_{c2}(\phi)$. Only by including the nematic contribution of the twins did we achieve good agreement with the experimental data for FeSe, as well as for other nematic superconductors -- the kagome superconductor CsV$_3$Sb$_5$ \cite{xiang2021twofold} and bismuth selenide \cite{pan2016rotational}. Our theoretical analysis is based on Ginzburg-Landau theory in the vicinity of $T_c$, where the upper critical field is determined mainly by the band with the largest $H_{c2}$ \cite{ZhitomirskyPRB2004,GurevichReview2007}. We also discuss the weak in-plane anisotropy of the normal-state conductivity, which we attribute to finite-size and domain-boundary effects rather than to a uniform effective conductivity tensor \cite{CondAnisFeSePRL2016,Grigoriev2023FeSe}.

\section{Experimental details}

\subsection{Crystal growth and characterization}

\begin{figure}[h]
	\center
	\includegraphics[height=80mm]{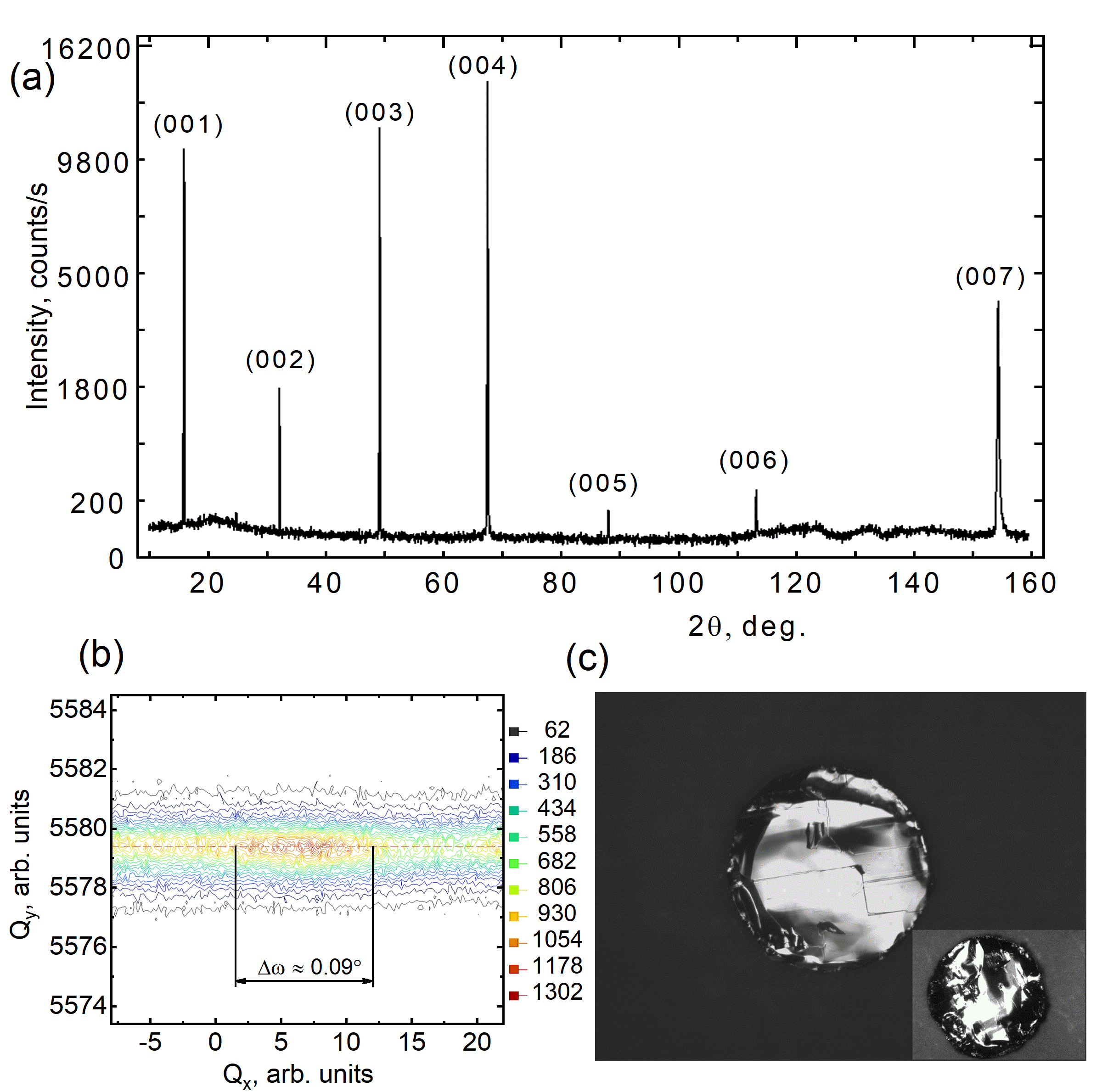}
	\caption{(a) Diffraction pattern of an FeSe crystal. (b) Two-dimensional reciprocal-space map near the $(004)$ reflection. The vertical-axis value $Q_y = 5579.1$ corresponds to an interplanar spacing $d(004) = 1.380733$\,\AA , i.e. $c = 5.5229$\,\AA . The horizontal axis $Q_x$ ranging from -8 to 22 corresponds to a crystallite misorientation of $0.3^{\circ}$ in direct space. Misorientation of the central block is $0.09^{\circ}$ (c) Micrograph of the crystals used for upper critical field measurements.}
	\label{Fig1}
\end{figure}

The plate-like single crystals of tetragonal (P4/nmm) FeSe$_{1-x}$
superconductors were grown using the KCl--AlCl$_3$ flux technique in which
crystals grown under a permanent gradient of temperature in the SiO$_2$ ampoule
\cite{Chareev2013,Chareev2016}. Quality of our crystals is very high. This can be seen from
enhanced X-ray peak intensities (see Fig. \ref{Fig1}a), that let us obtain
full spectre up to (007) peak with diffraction angle $2\theta =155.03^\circ$.

The lattice parameters are $c=5.52291\mathring{A}$, 
$a=3.77144\mathring{A} ,~b=3.77162\mathring{A}$ with a 
small difference in the basal plane. Bulk single
crystals, we used in this work were $2\times 2\times 0.4$ mm and $2\times 3\times
0.5$ in size.

Panel b of Fig. \ref{Fig1} shows a two-dimensional X-ray graph near a $(004)$ reflection. In the program Panalytical Epitaxy the value for the vertical axis $Q_y$ is
\cite{PhysRevB.53.15688} $Q_{x}=\sin\theta _{B}\, 
\cos(\theta _{B}-\omega )$, where $\theta _{B}$
corresponds to the value Bragg diffraction angle and $\omega $ is the incidence angle
of the x-ray beam on the sample. For the symmetrical reflection (004) $%
\theta _{B}$ $\sim \omega $ and the value of $Q_y = 5579.1$, labeled
with a dashed line, corresponds to the sine of the Bragg diffraction
angle or to the interplanar distance $d(004)=1.380733$ $\mathring{A}$ for
the wavelength $\lambda =1.540598\mathring{A}$, which gives $c=5.52293 
\mathring{A}$.

This value is the same for all sample blocks, indicating that there is no
spread in the lattice parameter along the c axis. The value along the
horizontal axis $Q_x=\sin\theta_B*\sin(\theta_B-\omega)$ corresponds to 
incident angle misorientation from $(004)$ lattice plane. The $Q_x$ range of -8 $\div 22 *10^{-4}$
is associated with the misorientation $\delta\phi$ = 0.3$^\circ$ of reflecting planes $(004)$ in the
direct space. The central block is misoriented less than 0.1$^\circ$.


\subsection{Anisotropy of conductivity in basal plane: sample preparation
	and experiment}

\begin{figure}[h]
	\center
	\includegraphics[width=0.5\textwidth]{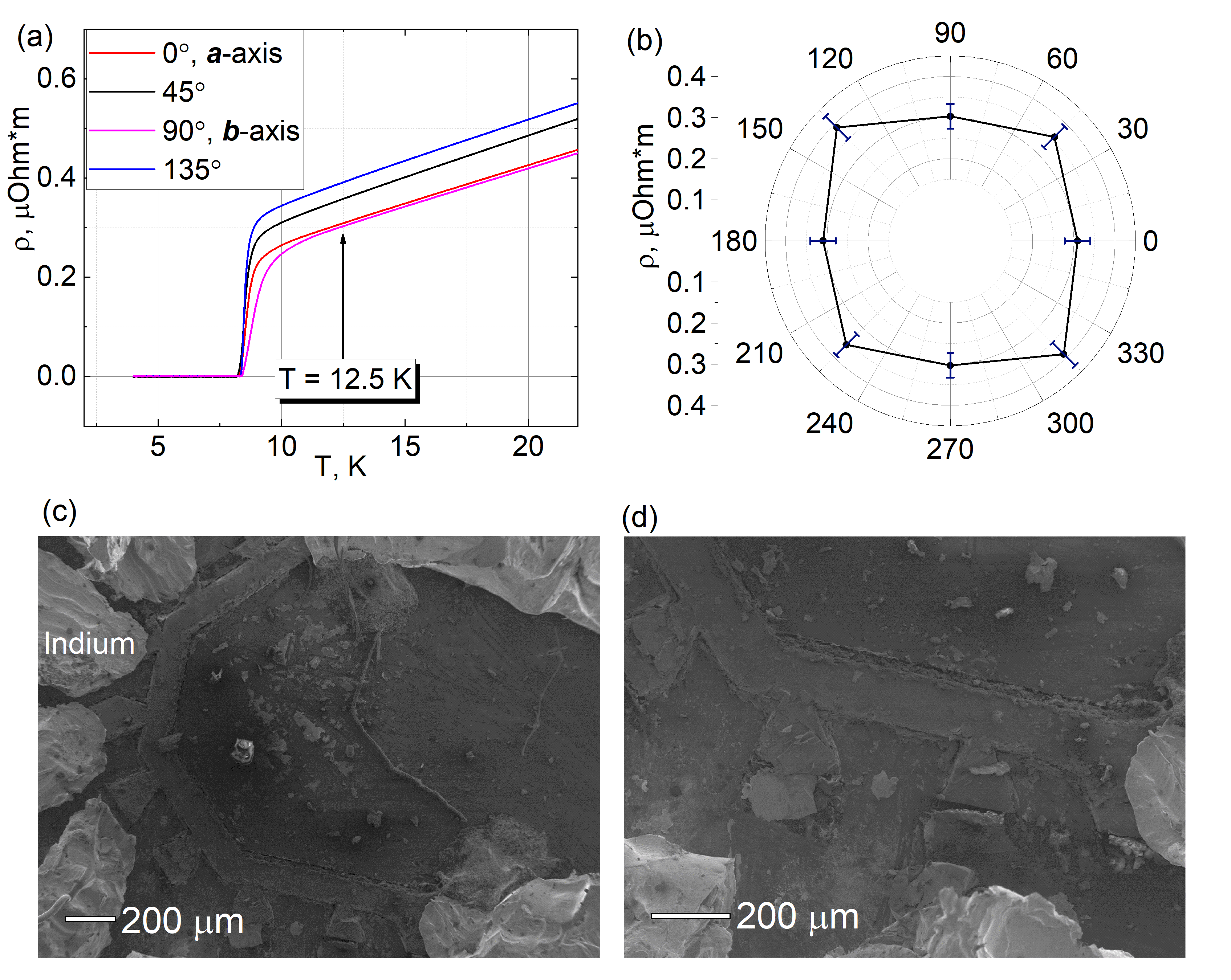}
	\caption{(a) Resistivity temperature dependence for four microbridges with different current orientations in ab-plane. (b) Resistivity angle dependence in normal state at $T = 12.5$K. (c) and (d) Micrographs of the strips.}
	\label{FigCondAnis}
\end{figure}

For our conductivity experiments we had to make a specific sample geometry.
Sample was glued to a Si/Si0$_2$ substrate and then we used a pulse laser to make a structure of our FeSe crystal. Thickness of laser beam was
5mkm in radius. One of resulting structures is shown in panels c and d of Fig. \ref{FigCondAnis}.
Each of the sample strips (microbridges) corresponds to a certain crystal direction. Whole
structure has one pair of current leads and each strip has its own pair
of potential leads made from the bulk.

The purpose of making one 'big' sample structure (instead of several smaller
structures, each representing either of the crystallographic directions,
which would have been easier to perform) was to make sure, that all the
sample parts are situated in the same crystal spot and as close to each
other as possible and made in one technical process. Thus we were certain
that all the microbridges are in the same conditions (i.e. temperature) and can be
measured simultaneously during one experiment.

Temperature behavior of resistivity of our structure is shown in Fig. \ref{FigCondAnis}(a).
Fig. \ref{FigCondAnis}(b) shows a polar graph for resistivity in T=12.5K.

\subsection{Upper critical field, and its angular behavior in basal plane}

\begin{figure}[h]
	\center
	\includegraphics[height=120mm]{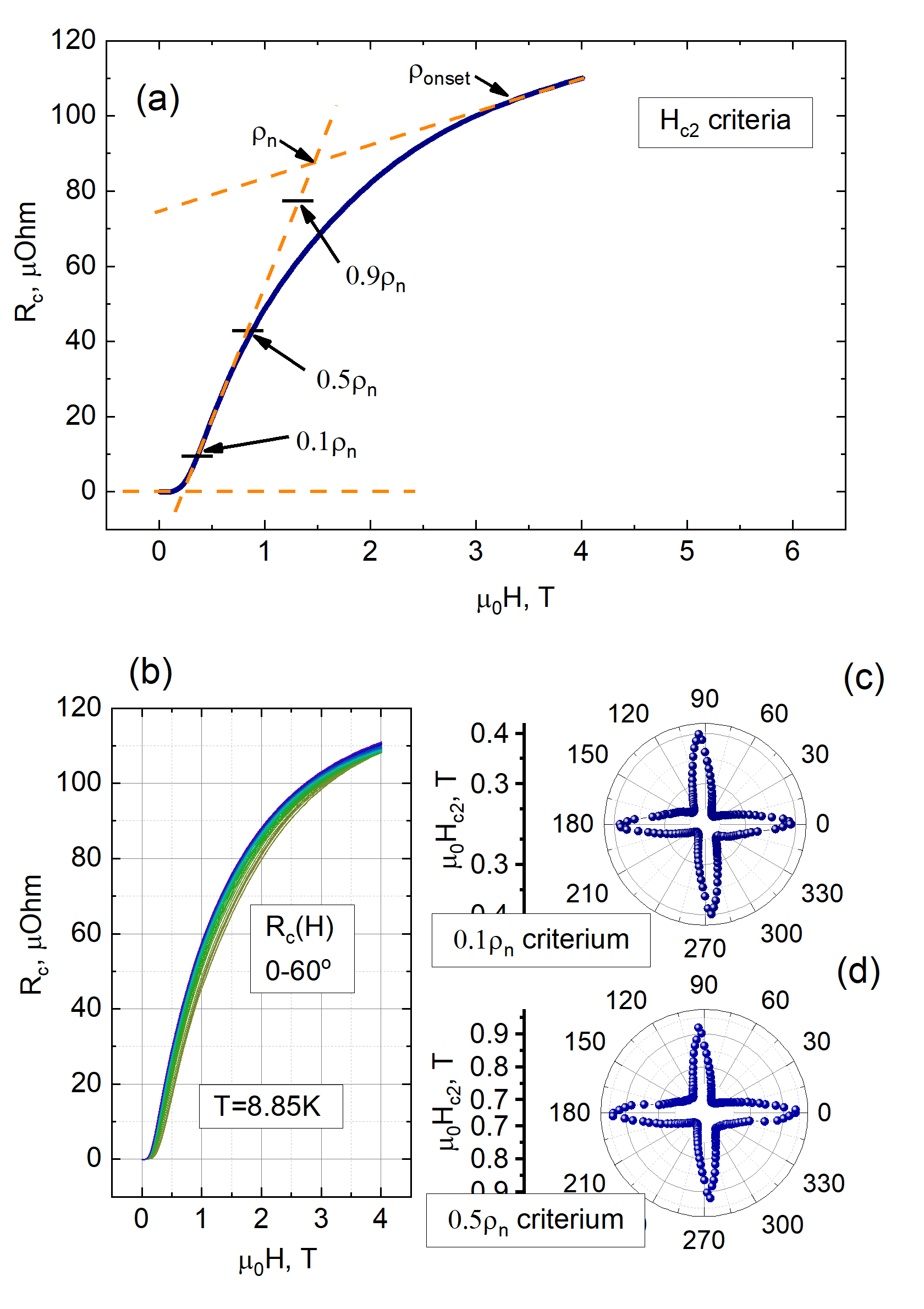}
	\caption{(a) Resistivity field dependence near $T_c$ with different upper critical field criteria. (b) Resistivity field dependencies in different field orientation within ab-plane. For clarity only 0-60$^\circ $ are shown. Measurements were done in 0-180$^\circ $ with 2$^\circ $ step. (c) and (d) Upper critical field angular dependence obtained at different criteria.}
	\label{FigHc2Exp}
\end{figure}

For our $H_{c2}$ studies we used several experimental setups with different
contact geometries, shown in the inset of Fig. \ref{FigHc2Exp}a. Also, in order to minimize
geometrical factor we we carefully ground our crystals to a
disk-shaped sample.

Field dependencies of c-axis resistivity and upper critical field criteria
are shown in Fig \ref{FigHc2Exp}. One must notice, that superconducting transition
smoothly shifts back and forth with the changing of field orientation in the
ab-plane. All curves were measured in positive and negative fields and
symmetrized in order to avoid any contribution from Hall effect, that can
arise from small misalignment of potential contacts.

Resulting angle behavior of upper critical field for temperature T=8.85K is
shown in Fig.\ref{FigHc2Exp}(c). The choice of the temperature is easy to explain. We
wanted to have a full superconducting transitions for all angles, but also
we had to stay rather close to $T_{c}$ , so that G.-L. theory is applicable
for theoretical treatment. For comparison we show (see Fig. \ref{FigHc2Exp}(c)) $%
H_{c2}(\theta )$ curves for different $H_{c2}$ criteria.

\section{Theoretical interpretation of the observed tetragonal anisotropy}

The FeSe monocrystals below the nematic transition temperature have some
anisotropy of electron spectrum in the conducting planes, and the electron
conductivity along two perpendicular main axes ($a$ and $b$) differ by $5$-$%
10$\% depending on temperature and external stress (see Fig. 2 of Ref. \cite%
{CondAnisFeSePRL2016}). The extracted zero-stress anisotropy of resistivity
below the nematic transition is even less and does not exceed $5$\% at any
temperature (see Fig. 2b of Ref. \cite{CondAnisFeSePRL2016}). However, the
real samples are heterogeneous and consist of a large number of monocrystals
with the most conducting axes either along $a$ or $b$. On average, the
volume fractions of monocrystals with two perpendicular orientations are
equal to each other. Therefore, these samples do not show such a high
anisotropy. Our theoretical interpretaion of the observed data is
essentially based on this heterogeneous sample structure.

\subsection{Tetragonal resistivity modulation}
\label{SecTetraR}

First, let us comment on the tetragonal modulation of electric conductivity,
observed in our experiment and shown in Fig. \ref{FigCondAnis}b. 
For any conductivity tensor $\sigma_{ij}$ only an
orthorombic but not tetragonal modulation in the angular dependence of the
conductivity value is possible. This can be easily checked by multiplying an electric field 2D vector $E_{j}=(E_x,E_y)=E_0(\cos\phi ,\sin\phi )$ by a general symmetric 2D conductivity tensor $\sigma_{ij}$, which is diagonal when coordinate axes are along the crystal main axes: $\sigma_{ij}=diag \{\sigma_{xx},\sigma_{yy}\}$. The resulting current density ${\rm \boldsymbol{j}}_i=\sum_j\sigma_{ij}E_{j}=E_0(\sigma_{xx}\cos\phi ,\sigma_{yy}\sin\phi )$, and the conductivity $\sigma (\phi )=|{\rm \boldsymbol{j}}(\phi )|/E_0=\sqrt{\sigma_{xx}^2\cos^2\phi +\sigma_{yy}^2\sin^2\phi }=\sqrt{(\sigma_{xx}^2 +\sigma_{yy}^2)/2 +(\sigma_{xx}^2 -\sigma_{yy}^2)\cos (2\phi )/2}$ has only an orthorombic $\cos (2\phi )$ but not tetragonal $\cos (4\phi )$ angular modulation. We explicitly illustrate this for the case
of elliptic electron dispersion in Appendix A. 
If the average volume ratios of nematic domains along $x$ and $y$ axes are equal, which corresponds to very large domain number or large sample size as compared to domain size, then $\sigma_{xx}=\sigma_{yy}$ and there is no any angular modulation of conductivity. This
in-plane isotropy was explicitly obtained for FeSe \cite{Grigoriev2023FeSe}
in the model of randomly distributed elongated superconducting islands
along $x$ and $y$ orthogonal in-plane directions in a metallic matrix,
treated within the Maxwell-Garnette approximation.
Hence, if the conductivity in such heterogeneous media is described by any uniform effective conductivity
tensor, no tetragonal conductivity modulation should be observed. 

\begin{figure}[h]
	\includegraphics[height=50mm]{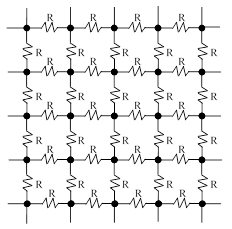} 
	\includegraphics[height=50mm]{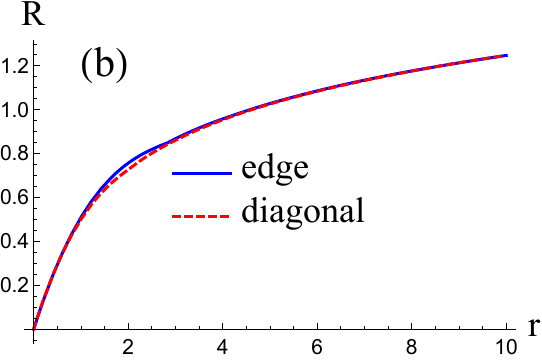}
	\caption{Illustration (a) of the infinite quadratic resistance mesh and (b)
		its resistance $R$ as a function of distance $r$ between the nodes along the
		square edge and diagonal. This figure shows no tetragonal modulation of the
		resistance of this mesh for very long distances $r$ and large samples as compared to domain size.}
	\label{FigRmesh}
\end{figure}

For a non-uniform and anisotropic resistivity distribution in finite-size samples, 
the tetragonal resistivity modulation is possible, as we show below. 
However, for infinite-size samples even the tetragonal modulation of resistivity blocks does not lead to the tetragonal resistivity modulation of the entire sample.  
To show this, we first consider an infinite square mesh of equal resistances $R$,
as illustrated in Fig. \ref{FigRmesh}. This resistance mesh may indicate
some anisotropy properties of our physical system in FeSe, where the nematic
domains are also oriented along two orthogonal in-plane directions. 
 The
superposition method gives the resistance of this mesh between arbitrary
nodes \cite{Venezian1994R,Atkinson1999R}. The well-known results are for the
resistance between the nearest neighbors of this mesh along the square edge 
$R_{edge}=R\left( 1,0\right) =R/2$ and along its diagonal $R_{diag}=R\left(
1,1\right) =2R/\pi $. However, we take the resistance values between the
nodes of a larger square $10\times 10$ \ from Ref. \cite{Venezian1994R}, in
particular, $R\left( 10,0\right) =1.247$ and $R\left( 7,7\right) =1.244$,
because the corresponding distances are very close: $7\sqrt{2}\approx 9.9$.
Since $7\sqrt{2}\neq 10$, the distances between the edge node $\left(
10,0\right) $ and diagonal node $\left( 7,7\right) $ differ, and an accurate
comparison can be done using the extrapolation of $R\left( N,N\right) $. To
increase the accuracy of this extrapolation, we use not only the nearest
values of resistance along the diagonal, $R\left( 6,6\right) =1.195$ and $%
R\left( 8,8\right) =1.287$, but also all $N\in \left[ 0,10\right] $. The
corresponding result is given in Fig. \ref{FigRmesh}b. It shows no
tetragonal angular modulation of the resistance of this infinite resistance
mesh. For our FeSe case this example suggests that the observed tetragonal resistivity
anisotropy comes due to the finite sample size and boundary effects 
rather than from the electronic structure of FeSe alone.

The more accurate resistance calculation between arbitrary points of this
mesh, beyond the superposition method, is still under study \cite%
{Wu_2004,Essam_2009,Asad2009R,Spivak2021R,Bairamkulov2019,Bairamkulov2020},
especially for finite-size samples \cite%
{Wu_2004,Essam_2009,Bairamkulov2019,Bairamkulov2020} which are more relevant
to our physical system. These results show that the tetragonal resistivity
modulation indeed appears for finite-size resistivity mesh, for example, as
illustrated in Figs. 2 and 4 of Ref. \cite{Bairamkulov2020}. This tetragonal
modulation of a finite rectangular mesh has a clear physical origin: for a
finite rectangular sample the number of random walks between the nodes on
the opposite sides of the square is larger than between the opposite
diagonal nodes. This enhances the resistivity between diagonal nodes as
compared to side nodes, in agreement with our experiment. 
For the
quantitative description of resistivity anisotropy one needs to study more
carefully the boundary effects on the electric current, both between the
nematic domains in FeSe and on the sample surface.

\subsection{Upper critical field}

In contrast to conductivity, the observed tetragonal anisotropy of the upper
critical field $H_{c2}\left( \varphi \right) $ can be explained without
involving of boundary effects, because the experimentally measured upper
critical field in the heterogeneous media is, approximately, equal to the
largest $H_{c2}$ for the monocrystals aligned along $x$ and $y$ axes:%
\begin{equation}
H_{c2}^{tot}\left( \varphi \right) \approx \max \left\{ H_{c2}\left( \varphi
\right) ,H_{c2}\left( \varphi +90^{\circ }\right) \right\} .  \label{Htot}
\end{equation}%
This comes from the fact that if only a half of monocrystals in the
heterogeneous media undergo the superconducting transition, the total
conductivity is reduced strongly, more than two times, and both used $H_{c2}$
criteria give the onset of superconductivity. Hence, contrary to conductivity, 
the tetragonal anisotropy of $H_{c2}\left( \varphi \right) $ may arise from 
the orthorhombic modulation of $H_{c2}\left( \varphi \right) $ in each of FeSe 
nematic domains. 

Below we consider three possible reasons (mechanisms) of the observed tetragonal angular 
modulation of $H_{c2}$ in FeSe. Two of them come from two different effects of the
nematic domain structure in FeSe and one from the SC order parameter. 
The simplest mechanism is (i) the orthorhombic 
anisotropy of electron dispersion and of $H_{c2}\left( \varphi \right) $ 
inside each nematic FeSe domain, which according to Eq. \eqref{Htot} produces a tetragonal 
$H_{c2}\left( \varphi \right) $ modulation in the whole sample. This scenario is 
quantified in Sec. \ref{SecDispersionScenario}. 
Also the observed $H_{c2}$ tetragonal anisotropy may come (ii) from
the tetragonal modulation of SC order parameter, as studied in Sec. \ref{SecOrderParameterScenario}. 
(iii) The third possible mechanism comes from the boundaries between the
nematic domains, as considered in Sec. \ref{SecDomainScenario}.  In the next section we
consider all these three possible reasons of the observed tetragonal angular
modulation of $H_{c2}$ and argue that only the third one properly explains
our experimental observations. Hence, we conclude that the boundaries between the
nematic domains gives the main contribution to the observed tetragonal modulation 
of $H_{c2}$, although two other effects may also contribute.

\section{Possible origins of the tetragonal anisotropy of upper critical
field}
\label{SecTetraHc2}

The upper critical field $H_{c2}$ and its anisotropy in multiband
superconductors were extensively studied last 15 years in connection with MgB%
$_{2}$ and later Fe-based superconductors. The theoretical study of this
problem have shown\cite{ZhitomirskyPRB2004,GurevichReview2007} that $%
H_{c2}^{tot}$ in multiband superconductors at every point on the phase is
determined mainly by the band where $H_{c2}$ is higher and (if the
difference between $H_{c2}$ in two bands is large) almost coincides with $%
H_{c2}$ calculated for this one band (see Eq. (20) of Ref. \cite%
{ZhitomirskyPRB2004} or Fig. 3 of Ref. \cite{GurevichReview2007}). In
particular, this often results to an upward curvature of the $H_{c2}\left(
T\right) $ curve. In our compound 
$H_{c2}$ is also determined mainly by one band with highest $H_{c2}$. Hence,
we apply the one-band formulas to study $H_{c2}$ anisotropy.

\begin{figure}[htb]
\includegraphics[width=0.5\textwidth]{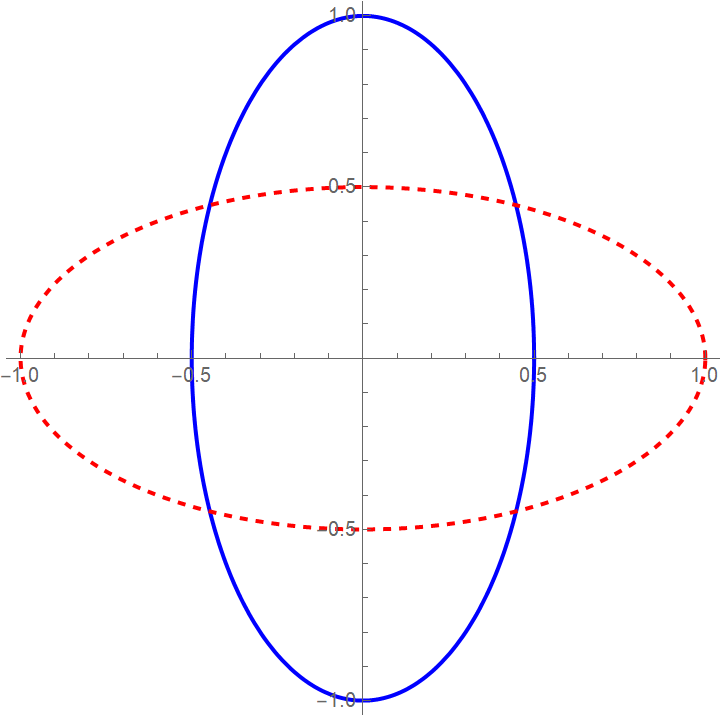}
\caption{The angular dependence of the upper critical fields of monocrystal oriented in two perpendicular directions, 
given by Eq. (\protect\ref{Hmon}) at $\protect\gamma =2.0$: $H_{c2}\left( \varphi \right) /H_{c2}^{max}$ (solid blue curve), 
and $H_{c2}\left( \protect\varphi +90^{\circ }\right) /H_{c2}^{max}$ (dashed red curve). 
The measured (total) upper critical field, given by their maximal value according to Eq. (\ref{Htot}), has a tetragonal modulation as shown in Fig. \ref{FigHtetr}. }
\label{FigH1}
\end{figure}

\begin{figure}[htb]
\includegraphics[width=0.5\textwidth ]{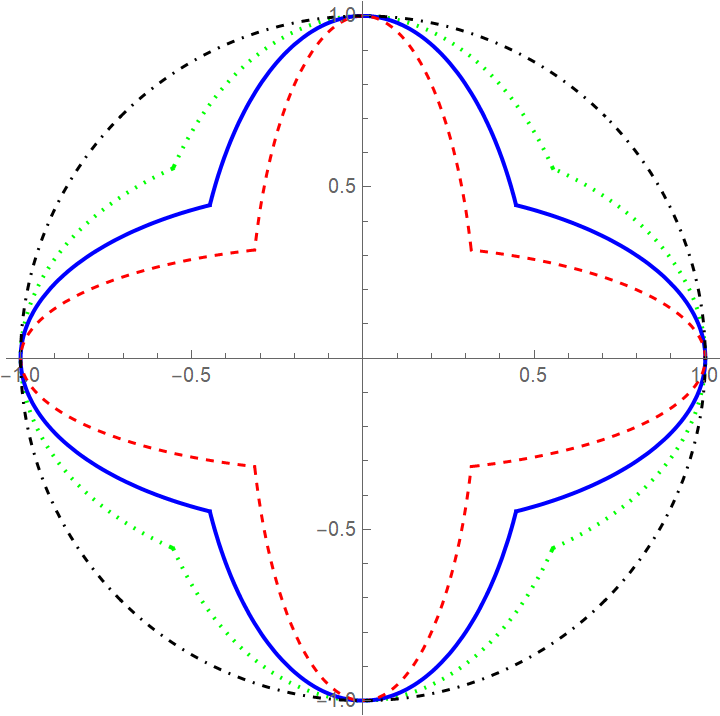}
\caption{The angular dependence of the upper critical fields $%
H_{c2}^{tot}\left( \protect\varphi \right) /H_{c2}^{av}$ of heterogeneous
media, given by Eqs. (\protect\ref{Htot}) and (\protect\ref{Hmon}), at four
different values of $\protect\gamma $: $\protect\gamma =3$
(red dashed line), $\protect\gamma =2$ (blue solid line), $\protect\gamma =1.5$ (green dotted
line), and  $\protect\gamma =1$ (black dot-dashed circle). The tetagonal symmetry of $H_{c2}^{tot}\left( \protect%
\varphi \right) $ for $\gamma \neq 1$ is clear. The experimental data in Fig. \ref{FigHc2Exp} are best fit
at $\protect\gamma \approx 1.3-1.7$ depending on the criterium of SC onset. }
\label{FigHtetr}
\end{figure}

Within the anisotropic Ginzburg-Landau (GL) approximation, the angular
dependence interpolating $H_{c2}$ between two limiting values $H_{c2}^{x}$
and $H_{c2}^{y}$ has the ellipse shape \cite{Tinkham}%
\begin{equation}
\left( \frac{H_{c2}\left( \varphi \right) \sin \phi }{H_{c2}^{y}}\right)
^{2}+\left( \frac{H_{c2}\left( \varphi \right) \cos \phi }{H_{c2}^{x}}%
\right) ^{2}=1,  \label{HmonEq}
\end{equation}%
which rewrites as 
\begin{equation}
H_{c2}\left( \varphi \right) =\frac{H_{c2}^{y}}{\sqrt{\gamma ^{2}\cos
^{2}\phi +\sin ^{2}\phi }},  \label{Hmon}
\end{equation}%
where $\gamma \equiv H_{c2}^{y}/H_{c2}^{x}$, and the angle $\phi $ is
counted from the $x$-axis. The physical
origin of this parameter $\gamma \neq 1$ and the resulting anisotropy of
upper critical field $H_{c2}\left( \varphi \right) $ of detwinned
monocrystals is discussed in the next three subsections. 
This elliptic angular dependence
of upper critical field $H_{c2}$ corresponds to detwinned FeSe monocrystals
in the nematic phase and is illustrated in Fig. \ref{FigH1}. Substituting Eq. (\ref%
{Hmon}) to Eq. (\ref{Htot}), we obtain the tetragonal anisotropy of $%
H_{c2}^{tot}\left( \varphi \right) $, illustrated in Fig. \ref{FigHtetr}.
According to Eqs. (\ref{Htot}) and (\ref{Hmon}), 
\begin{eqnarray}
H_{c2}^{tot}\left( 0\right)  &=&H_{c2}^{tot}\left( 90^{\circ }\right)
=H_{c2}\left( 0\right) ,\   \label{Hrat} \\
H_{c2}^{tot}\left( 45^{\circ }\right)  &=&H_{c2}\left( 0\right) \frac{\min
\left\{ 1,\gamma \right\} }{\sqrt{\left( 1+\gamma ^{2}\right) /2}}%
<H_{c2}\left( 0\right) .  \label{H45}
\end{eqnarray}%
If we take $\gamma >1$, then Eq. (\ref{H45}) gives 
\[
\gamma =\sqrt{2\left( \frac{H_{c2}^{tot}\left( 0\right) }{H_{c2}^{tot}\left(
45^{\circ }\right) }\right) ^{2}-1}.
\]

In experiment the ratio $H_{c2}^{tot}\left( 0\right) /H_{c2}^{tot}\left(
45^{\circ }\right) \approx 1.3$ for $0.5\rho _{n}$ criterium (see Fig. \ref{FigHc2Exp}),
which gives $\gamma =1.54$. For $0.1\rho _{n}$ criterium the ratio $%
H_{c2}^{tot}\left( 0\right) /H_{c2}^{tot}\left( 45^{\circ }\right) \approx
1.2$ (see Fig. \ref{FigHc2Exp}), which gives even higher value $\gamma \approx 2.0$. 
Below we argue that such high tetragonal anisotropy of $H_{c2}^{tot}\left( \varphi
\right) $ cannot be explained by only the anisotropy of electron dispersion in nematic domains,
and unlikely by the tetragonal modulation of the SC order parameter. 
Moreover, the shape of $H_{c2}(\phi )$ angular dependence is not consistent 
with either of these two possible explanations (see subsections \ref{SecDispersionScenario} 
and \ref{SecOrderParameterScenario}). On the other hand, 
as we show below, the value and shape of this tetragonal $H_{c2}(\phi )$ modulation 
can be quantitatively explained by the nematic domain boundary effects (see subsection \ref{SecDomainScenario}).

\subsection{One-band formulas for $H_{c2}$ in homogeneous anisotropic
superconductor}

The superconducting order parameter in the general case is a function of two
wave vectors:%
\begin{equation}
\Delta \left( \mathbf{k}_{1},\mathbf{k}_{2}\right) =\Delta _{\mathbf{q}%
}\left( \mathbf{k}\right) =\Delta \left( \mathbf{q}\right) \psi \left( 
\mathbf{k}\right) , 
\label{DeltaSC}
\end{equation}%
Here $\mathbf{k=k}_{1}$ is the momentum of an electron in a Cooper pair. In
the case of isotropic s-pairing, $\psi \left( \mathbf{k}\right) =const=1$,
but in general case, studied below, $\psi \left( \mathbf{k}\right) \neq
const $. The nonzero vector $\mathbf{q=k}_{1}\mathbf{+k}_{2}$ gives the
spatial modulation of the SC order parameter $\Delta \left( \mathbf{r}%
\right) =\int d\mathbf{q}\Delta \left( \mathbf{q}\right) e^{i\mathbf{qr}}$.
Such a modulation corresponds to the non-uniform Larkin–Ovchinnikov–Fulde–Ferrell 
phase\cite{FFLOFF,FFLOLO} and will be ignore below. In the Ginzburg-Landau (G-L)
approximation, valid in the proximity to superconducting transition
temperature $T_{c}$, the $i$-component of the upper critical field in clean
one-band superconductors is given by 
\begin{equation}
H_{c2}^{i}\left( T\right) =e_{ijk}\frac{\left( T_{c}-T\right) c}{e\hbar }%
\sqrt{m_{jj}m_{kk}},  \label{Hcm}
\end{equation}%
where $e_{ijk}$ is the antisymmetric tensor of rang 3, $c$ is light
velocity, and the mass tensor $m_{jk}$ is diagonal (for at least orthorombic
crystal symmetry) and given by the integral of electron velocity $v_{i}$
over the Fermi surface (FS) $\sigma _{F}$:\cite{Melik} 
\begin{eqnarray}
\frac{1}{m_{jk}} &=&\frac{7\zeta \left( 3\right) }{12\pi ^{2}T}\frac{\int 
\mathbf{v}_{j}\mathbf{v}_{k}\psi ^{2}\left( \mathbf{k}\right) d^{3}\mathbf{%
k\,}\delta \left( \varepsilon \left( \mathbf{k}\right) -E_{F}\right) }{\int
\psi ^{2}\left( \mathbf{k}\right) d^{3}\mathbf{k\,}\delta \left( \varepsilon
\left( \mathbf{k}\right) -E_{F}\right) }  \label{mjk0} \\
&=&\frac{7\zeta \left( 3\right) }{12\pi ^{2}T}\int \mathbf{v}_{j}\mathbf{v}%
_{k}\psi ^{2}\left( \mathbf{k}\right) \frac{d\sigma _{F}}{\left\vert \mathbf{%
v}\right\vert }/\int \frac{d\sigma _{F}}{\left\vert \mathbf{v}\right\vert },
\nonumber  \label{mjk0m}
\end{eqnarray}%
where $\zeta \left( 3\right) \approx 1.202$. This integral differs from Eq. (%
\ref{s1}) by the additional factor $\psi ^{2}\left( \mathbf{k}\right) $. 
In layered quasi-2D metals, where the FS is a warped cylinder, to
calculate these integrals it is convenient to use the cylindrical 
coordinates $\left( r,\phi ,z\right) $, where $x=r\cos \phi $ and $y=r\sin \phi $. In
the momentum space these cylindrical coordinates are $\left( k_{r},\phi ,k_{z}\right) $. 
The FS is determined
by the function $k_{rF}\left( \phi ,k_{z}\right) $, and a point on the FS is
determined by two coordinates $\left( \phi ,k_{z}\right) $. For simplicity
we assume a weak $k_{z}$ dispersion, i.e. $\varepsilon \left( \mathbf{k}%
\right) \approx \varepsilon \left( \mathbf{k}_{\parallel }\right) $, which
corresponds to experimental situation in layered conductors. Then the
in-plane electron velocity $v_{\parallel }=\sqrt{v_{x}^{2}+v_{y}^{2}}%
=v_{\parallel }\left( \phi ,k_{z}\right) \approx v_{\parallel }\left( \phi
\right) $.

\subsection{Hc2 anisotropy from electron dispersion}
\label{SecDispersionScenario}

The in-plane anisotropy of the mass tensor $m_{jk}$ may come from the
anisotropy of electron velocity $\mathbf{v}=\left( v_{x},v_{y}\right) $,
from the anisotropy of SC order parameter $\psi ^{2}\left( \mathbf{k}\right) 
$, or from the both. The calculation in the first case $\psi ^{2}\left( 
\mathbf{k}\right) =const$ is equivalent to the calculation of conductivity
tensor in Eq. (\ref{s1}), because Eq. (\ref{mjk0}) simplifies to 
\begin{eqnarray*}
\frac{1}{m_{xx}} &=&\frac{7\zeta \left( 3\right) }{12\pi ^{2}T}\frac{\int 
\mathbf{v}_{x}^{2}d^{3}\mathbf{k\,}\delta \left( \varepsilon \left( \mathbf{k%
}\right) -E_{F}\right) }{\int d^{3}\mathbf{k\,}\delta \left( \varepsilon
\left( \mathbf{k}\right) -E_{F}\right) }, \\
\frac{1}{m_{yy}} &=&\frac{7\zeta \left( 3\right) }{12\pi ^{2}T}\frac{\int 
\mathbf{v}_{y}^{2}d^{3}\mathbf{k\,}\delta \left( \varepsilon \left( \mathbf{k%
}\right) -E_{F}\right) }{\int d^{3}\mathbf{k\,}\delta \left( \varepsilon
\left( \mathbf{k}\right) -E_{F}\right) }.
\end{eqnarray*}%
For elliptic dispersion in Eq. (\ref{Eelliptic}) we obtain 
\begin{eqnarray}
\frac{1}{m_{xx}} &=&\frac{7\zeta \left( 3\right) }{12\pi ^{2}T}\frac{\left(
2\pi \right) ^{2}E_{F}}{\hbar ^{2}d}\sqrt{\frac{1-\beta }{1+\beta }}/I_{1} 
\nonumber \\
&=&\frac{7\zeta \left( 3\right) }{12\pi ^{2}T}\frac{E_{F}}{m}\left( 1-\beta
\right) ,  \label{mxx}
\end{eqnarray}%
and%
\begin{eqnarray}
\frac{1}{m_{yy}} &=&\frac{7\zeta \left( 3\right) }{12\pi ^{2}T}\frac{\left(
2\pi \right) ^{2}E_{F}}{\hbar ^{2}d}\sqrt{\frac{1+\beta }{1-\beta }}/I_{1} 
\nonumber \\
&=&\frac{7\zeta \left( 3\right) }{12\pi ^{2}T}\frac{E_{F}}{m}\left( 1+\beta
\right) ,  \label{myy}
\end{eqnarray}%
where we denote the integral%
\begin{eqnarray}
I_{1} &\equiv &\int d^{3}\mathbf{k\,}\delta \left( \varepsilon \left( 
\mathbf{k}\right) -E_{F}\right)  \nonumber \\
&=&\frac{2\pi }{d\hbar ^{2}}\int_{0}^{2\pi }d\phi \left. \frac{k\mathbf{~}}{%
\partial \varepsilon \left( k,\phi \right) /\partial k}\right\vert
_{k=k_{F}\left( \phi \right) }  \nonumber \\
&=&\frac{2\pi m}{d\hbar ^{2}}\int_{0}^{2\pi }\frac{d\phi \mathbf{~}}{1-\beta
\cos 2\phi }=\frac{\left( 2\pi \right) ^{2}m}{d\hbar ^{2}\sqrt{1-\beta ^{2}}}%
,  \label{I1}
\end{eqnarray}%
Eqs. (\ref{mxx}) and (\ref{myy}) are in agreement with Eq. (\ref{mxmy}),
because the integral in Eq. (\ref{mjk0}) at $\psi ^{2}\left( \mathbf{k}%
\right) =const$ is the same as in Eq. (\ref{s1}). Thus, for elliptical
dispersion 
\begin{equation}
\frac{H_{c2}^{y}}{H_{c2}^{x}}=\sqrt{\frac{m_{xx}}{m_{yy}}}=\sqrt{\frac{%
1+\beta }{1-\beta }}=\sqrt{\frac{\sigma _{yy}}{\sigma _{xx}}}\approx 1+\beta
.  \label{Hc2E}
\end{equation}%

The diagonal conductivity $\sigma _{jj}$ contains the
same integral as in the numerator of Eq. (\ref{mjk0}).\cite{Abrikosov1988Fundamentals,Mahan}
Hence, for $\psi ^{2}\left( \mathbf{k}\right) =const$, the expected
conductivity anisotropy $\sigma _{xx}/\sigma _{yy}\approx $ $%
m_{yy}/m_{xx}=\left( H_{c2}^{x}/H_{c2}^{y}\right) ^{2}\approx 1.7$ is large
and would have been detected if present.

Experimentally the electron conductivity along two perpendicular main axes ($%
a$ and $b$), measured in strain-detwinned FeSe single crystals\cite%
{CondAnisFeSePRL2016}, differ by less than $10$\% and by even less than $5$%
\% in the stress-free limit, suggesting $\beta <0.025$. This anisotropy in
electron dispersion is by far insufficient to explain the observed
tetragonal anisotropy of $H_{c2}$, which would correspond to $\beta \approx
\gamma -1\approx 0.6$. Thus, to explain the experimental observations on $%
H_{c2}$ anisotropy, the electron dispersion anisotropy is not sufficient,
and we need to consider something else, for example, the anisotropy of the
SC order parameter and/or the microscopic structure of crystal twinning.

\subsection{Hc2 anisotropy from SC order parameter}
\label{SecOrderParameterScenario}

Now we consider the second scenario, where $v_{\parallel }\left( \phi \right)
=const$ but $\psi \left( \mathbf{k}\right) \neq const$. Since the
Cooper-pair spin structure is spin-singlet, we exclude the p-wave
modulations, as well as superpositions $s+p$. The $s+d$ modulation has the
form 
\begin{equation}
\psi \left( \mathbf{k}\right) =\psi \left( \phi \right) \approx \psi
_{0}\left( 1-\alpha \cos 2\phi \right) \neq const.  \label{psi}
\end{equation}%
When $d\varepsilon \left( \mathbf{k}_{\parallel }\right) /dk_{r}=v=const$, $%
\left( v_{x},v_{y}\right) =v_{0}\left( \cos \phi ,\sin \phi \right) $, and
the integrals in Eq. (\ref{mjk0}) give%
\begin{eqnarray}
\frac{1}{m_{xx}} &=&\frac{7\zeta \left( 3\right) }{12\pi ^{2}T}\frac{\int
v_{x}^{2}\psi ^{2}\left( \phi \right) d\phi /v}{\int \psi ^{2}\left( \phi
\right) d\phi /v}  \nonumber \\
&=&\frac{7\zeta \left( 3\right) v_{0}^{2}}{12\pi ^{2}T}\frac{\int \cos
^{2}\phi \left( 1-\alpha \cos 2\phi \right) ^{2}d\phi }{\int \left( 1-\alpha
\cos 2\phi \right) ^{2}d\phi }  \nonumber \\
&=&\frac{7\zeta \left( 3\right) v_{0}^{2}}{12\pi ^{2}T}\frac{1-\alpha
+\alpha ^{2}/2}{2+\alpha ^{2}},
\end{eqnarray}%
and similarly%
\begin{eqnarray}
\frac{1}{m_{yy}} &=&\frac{7\zeta \left( 3\right) v_{0}^{2}}{12\pi ^{2}T}%
\frac{\int \sin ^{2}\phi \left( 1-\alpha \cos 2\phi \right) ^{2}d\phi }{\int
\left( 1-\alpha \cos 2\phi \right) ^{2}d\phi }  \nonumber \\
&=&\frac{7\zeta \left( 3\right) v_{0}^{2}}{12\pi ^{2}T}\frac{1+\alpha
+\alpha ^{2}/2}{2+\alpha ^{2}}.
\end{eqnarray}%
Thus, 
\begin{equation}
\frac{H_{c2}^{y}}{H_{c2}^{x}}=\sqrt{\frac{m_{xx}}{m_{yy}}}=\sqrt{\frac{%
1+\alpha +\alpha ^{2}/2}{1-\alpha +\alpha ^{2}/2}}\approx 1+\alpha +\alpha
^{2}/2.  \label{Hc2psi}
\end{equation}%

To fit the obtained experimental data on $H_{c2}(\phi )$ we need $\alpha
\approx \gamma -1 > 0.5$. Such a strong $d$-wave modulation of SC order
parameter is unlikely, because all unconventional SC order parameters are
suppressed by crystal disorder. The irregular crystal twinning of FeSe below
the nematic transition, giving the irregular domain structure, as well as
imperfect stoichiometry of FeSe$_{0.98}$ crystals, are possible sources of
crystal disorder which destroy the d-wave SC order parameter. 
The specific to Fe-based superconductors s$_{+-}$ paring \cite{Hirschfeld2011,Bang2017}, when the SC order 
parameter has opposite signs in the FS pockets located at the center and corners 
of the Brillouin zone (BZ), may give some tetragonal modulation of $H_{c2}(\phi )$. 
Moreover, even the s$_{++}$ paring, when the SC order parameter has the same sign 
on FS pockets located at the corners and center of BZ may also give some tetragonal 
modulation of $H_{c2}(\phi )$ because $\psi (\boldsymbol{k})$ then has a clear 
tetragonal modulation, which by symmetry allows a tetragonal modulation of  $H_{c2}(\phi )$. 
However, the proper quantitative description of this effect should be developed beyond 
the one-band approximation (\ref{Hcm}),(\ref{mjk0}) and its too simple generalization 
(\ref{Htot}) to multiband conductors, because according to Eqs. (\ref{Hcm}),(\ref{mjk0}) 
the tetragonal modulation of SC order parameter $\psi \left( \mathbf{k}\right) $ 
does not produce tetragonal modulation of $H_{c2}(\phi )$.
Therefore, from this mechanism we expect a smaller $H_{c2}(\phi )$ anisotropy than observed in our experiment.

The tetragonal $H_{c2}(\phi )$ modulation can be obtained from Eqs. (\ref{Hcm}),(\ref{mjk0}) 
for orthorhombic modulation of $\psi \left( \mathbf{k}\right) $ and  $H_{c2}(\phi )$ in each of 
the nematic FeSe domains, combined according to Eq. (\ref{Htot}) in the whole sample.   
When both the in-plane electron dispersion $\varepsilon \left( k,\phi
\right) $ given by Eq. (\ref{Eelliptic}) and the order parameter $\psi
\left( \mathbf{k}\right) $ given by Eq. (\ref{psi}) are anisotropic, in the
first order in $\alpha $ and $\beta $ from Eqs. (\ref{Hc2E}) and (\ref%
{Hc2psi}) one easily obtains $H_{c2}^{y}/H_{c2}^{x}\approx 1+\alpha +\beta $.
As we already mentioned, the $H_{c2}$ anisotropy expected only due to the
electron dispersion, as determined from the experimental data on
conductivity anisotropy in Ref. \cite{CondAnisFeSePRL2016}, is by an order
of magnitude less than what we need to explain the observed tetragonal $%
H_{c2}$ modulation. If combined with similarly weak orthorhombic modulation 
of $\psi \left( \mathbf{k}\right) $ it would still be much insufficient to 
explain our experiment. Hence, we need other possible sources of $H_{c2}$
anisotropy.

There is another reason why we think that both considered above mechanisms 
are not the main reasons of the observed tetragonal $H_{c2}(\phi )$ modulation.
Both these mechanisms predict a rather rounded shape of $H_{c2}(\phi )$ maxima 
(see Figs. \ref{FigH1} and \ref{FigHtetr}). In contrast, the observed  
$H_{c2}(\phi )$ maxima are sharp (see Fig. \ref{FigHc2Exp}). This feature also 
indicates that we need to look for another explanation of the observed 
tetragonal anisotropy of $H_{c2}$.

\subsection{Effect of crystal twinning and heterogeneity on $H_{c2}$}
\label{SecDomainScenario}

Below the nematic transition temperature $T_n\approx 90K$ FeSe has a domain structure,
 with domains oriented along $a$ and $b$ crystal axes. The STM measurements in
FeSe visualized \cite{FeSeTBPRL2012,FeSeTBPRB2015,FeSeTBSciRep2017,FeSeTBNatComm2021} 
the corresponding twin boundaries
(TB) directed mainly along $a$ and $b$ crystal axes and forming a maze
structure. The typical width of these TB $d_{TB}\sim 2$nm is comparable to
the SC coherence length $\xi \approx 5$nm, being much smaller that the
penetration depth $\lambda \sim 300$nm. The STM\ and STS measurements in
FeSe revealed \cite{FeSeTBPRL2012} that superconductivity is suppressed on
the TB, and in a magnetic field the vortices accumulate on TB. Therefore, one
expects that the upper critical field $H_{c2}$ along the conducting $ab$
plane is enhanced when directed along the TB, i.e. along the main crystal
axes. Qualitatively, the effect is similar to the enhancement of the
critical field along the boundaries of thin superconducting slabs or along
the conducting layers in the Lawrence-Doniach model \cite{Tinkham}. Both
models predict very large $H_{c2}$ enhancement along the TB. However, there
are several important quantitative differences, which make such an
enhancement weaker. First, the TB separating the SC domains are very narrow, 
$d_{TB}<\xi $, while the SC domains are not as narrow as in the
Lawrence-Doniach model. Second, the TB are not exactly regular: they have
finite length and their direction fluctuates with respect to the main
crystal axes. The effect of finite width of TB and of SC domains can be
analyzed using the Ginzburg-Landau approach \cite{Tinkham} provided the
proper boundary conditions describing TB in FeSe are known. The angular and
temperature dependence of $H_{c2}$ in SC superlattices with layers of finite
width comparable to $\xi $ was studied theoretically \cite{Takahashi1986,Glazman1987} 
to describe the experiments in artificial heterostructures. In
this case the $H_{c2}$ anisotropy is finite and depends on various
parameters, especially on the width of TB and SC domains, on the density of
electron states inside the TB, on the degree of SC supression inside the TB,
etc. In all cases for SC layers of finite width $d_{SC}\gtrsim \xi $ the
obtained \cite{Takahashi1986} $H_{c2}$ enhancement is from tens to hundred
percents, $\Delta H_{c2}\sim H_{c2}$, contrary to very large $\Delta H_{c2}$
in the Lawrence-Doniach model and in agreement with our experiment. The
effect of very thin TB on the angular and temperature dependence of $H_{c2}$
was also studied theoretically \cite{Koshelev1989,Burlachkov1990} to
describe the TB in YBaCuO cuprate superconductors. It was shown that the
slope $dH_{c2}/dT$ is always enhanced when the TB is along the magnetic
field \cite{Burlachkov1990}. However, quantitatively this effect can be
described only if the boundary condition for SC\ order parameter at TB is
known. Taking into account that the TB in FeSe are not regular, we postpone
a quantitative description of $H_{c2}$ enhancement along TB for future
investigations. However, we note that, in addition to direct STS
measurements of the LDOS on a TB, a quantitative comparison with experiment
of $H_{c2}$ enhancement along TB may give important information on TB
electronic and superconducting structure in various iron-based
superconductors.

\begin{figure}[h]
	\center %
	\includegraphics[width = 0.5\textwidth]{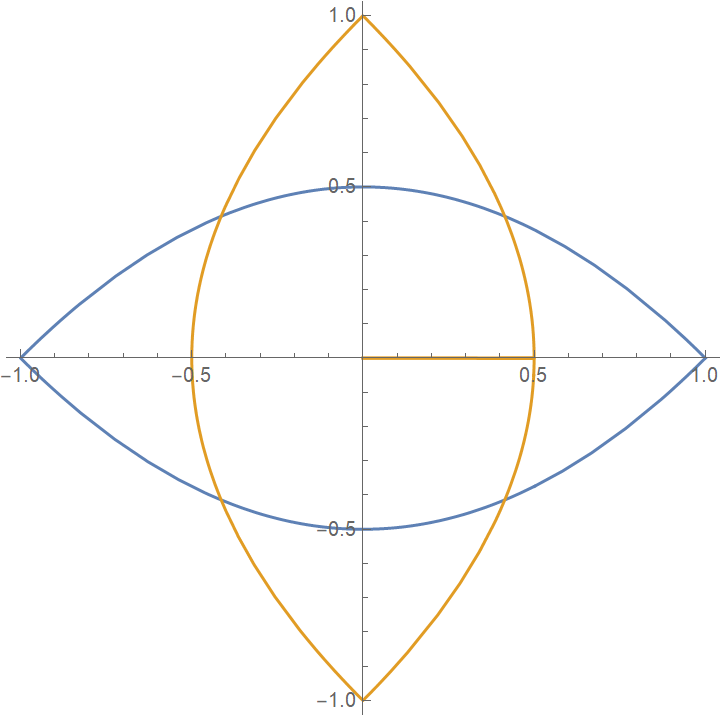}
	\caption{$H_{c2}\left( \protect\phi \right) $ given by Eqs. (\ref{Hc2Tinkh}) 
		or (\ref{Hc2New}) at $\gamma =0.5$ for the domains along $x$ (blue line) and $y$ (orange line).}
	\label{FigHc2Calc}
\end{figure}

\begin{figure}[h]
	\center %
	\includegraphics[width = 0.5\textwidth]{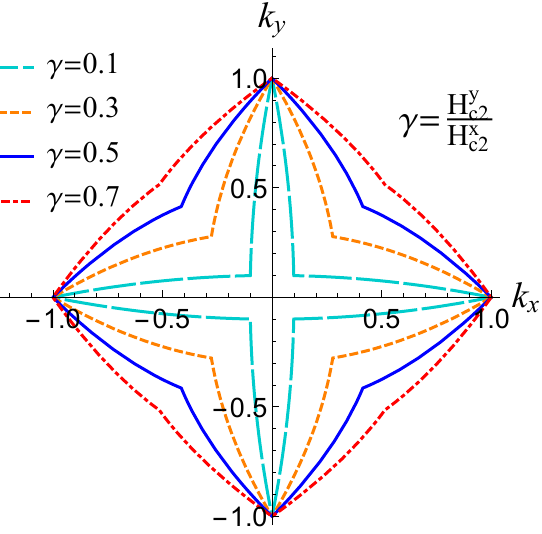}
	\caption{$H_{c2}\left( \protect\phi \right) $ given by Eqs. (\ref{Hc2Tinkh}) 
	or (\ref{Hc2New}) and \eqref{Htot} at various $\gamma \in [0.1,0.7]$ 
	for the sample consisting of elongated domains in two perpendicular directions, as in FeSe.}
	\label{FigHc2CalcTetra}
\end{figure}

The nematic domain boundaries are energetically unfavorable for
superconductivity, and the magnetic vortices are, usually, located along
these boundaries \cite{FeSeTBPRL2012}. Hence, we may consider a simplified
model of thin superconducting slabs of width $d<\sqrt{5}\lambda \left(
T\right) $ oriented along either $x$ or $y$ axes, where $\lambda \left(
T\right) $ is the temperature dependent penetration depth of magnetic field. 
In FeSe  $\lambda_{ab} \left( 0\right) \approx 450$nm \cite{Hc1FeSe2013,Hc1Pudalov2015}.
The critical magnetic field $H_{c2}$ in each slab is enhanced along its long
direction approximately according to the Tinkham formula \cite{Tinkham1963}%
\begin{equation}
\frac{H_{c2}\left( \varphi \right) \left\vert \sin \phi \right\vert }{\gamma
H_{c2}^{x}}+\left( \frac{H_{c2}\left( \varphi \right) \cos \phi }{H_{c2}^{x}}%
\right) ^{2}=1,  \label{Hc2Tinkh}
\end{equation}%
where, as before, $\gamma \equiv H_{c2}^{y}/H_{c2}^{x}$ and the angle $\phi $ is
counted from the $x$-axis. However, Eq. (\ref{Hc2Tinkh}) strongly differs from 
Eq. (\ref{HmonEq}): its first term is in the first instead of second power. 
In contrast to  Eq. (\ref{HmonEq}), Eq. (\ref{Hc2Tinkh}) does not have $%
x\longleftrightarrow y$ symmetry even at $\gamma =1$. Eq. (\ref{Hc2Tinkh}) 
describes the case when the SC domains are along the $x$ axis; then $%
H_{c2}^{x}>H_{c2}^{y}$, which means $\gamma <1$. The positive
solution of the quadratic equation (\ref{Hc2Tinkh}) is given by
\begin{equation}
\frac{H_{c2}\left( \varphi \right) }{H_{c2}^{x}}=\frac{\sqrt{4\cos ^{2}\phi
+\sin ^{2}\phi /\gamma ^{2}}-\sin \phi /\gamma }{2\cos ^{2}\phi }
\label{Hc2New}
\end{equation}
and shown in Fig. \ref{FigHc2Calc} at $\gamma =0.5$ by solid blue line. 
The orange line in Fig. \ref{FigHc2Calc} gives $H_{c2}\left( \varphi \right) $ 
rotated by $90^{\circ}$ and corresponding to the orthogonal domains along $y$ axis.

In Fig. \ref{FigHc2CalcTetra} we show $H_{c2}\left( \protect\phi \right) $ for the sample consisting of elongated domains in two perpendicular directions, as in FeSe, at various $\gamma \in [0.1,0.7]$. In each domain $H_{c2}\left( \protect\phi \right) $ is given by Eqs. (\ref{Hc2Tinkh}) or (\ref{Hc2New}), directly or rotated by $90^{\circ}$ depending on the domain orientation. The total $H_{c2}^{tot}\left( \protect\phi \right) $ of entire multi-domain sample, shown in Fig. \ref{FigHc2CalcTetra}, is obtained using \eqref{Htot}.

Note that the obtained  $H_{c2}\left( \protect\phi \right) $ dependence at its maxima, shown in Figs. \ref{FigHc2Calc} and \ref{FigHc2CalcTetra}  
is now sharp and even has a cusp, contrary to that shown in Figs. \ref{FigH1} and \ref{FigHtetr}. This is much closer to our experimental data shown in Fig. \ref{FigHc2Exp}. Hence, the domain-wall mechanism of tetragonal $H_{c2}\left( \protect\phi \right) $ anisotropy describes the observed effect much better than the $H_{c2}\left( \protect\phi \right) $ modulation from the anisotropy of electron dispersion or of SC order parameter. The amplitude of this modulation is also much better described by the domain-wall scenario considered in this subsection.

\section{Discussion and Conclusions}

Above we reported the observation of strong $H_{c2}(\phi )$ and weak $\rho (\phi)$ tetragonal anisotropy of the upper critical field and resistivity in the basal plane of FeSe high-quality crystals at ambient pressure. Various possible mechanisms of this anisotropy are suggested and evaluated. 

In a spatially inhomogeneous media the tetragonal symmetry of conductivity
was impossible in the simplest description in terms of effective
conductivity tensor of an infinite sample. Therefore, the finite-size effects due to nematic domain structure and finite sample size are important to explain this anisotropy, as considered in Sec. \ref{SecTetraR}. The nematic domains in FeSe are oriented not arbitrary but either along $x$ or along $y$ basal-plane axes, which results to tetragonal modulation.
In contrast to conductivity, the upper critical
field may have tetragonal symmetry even in infinitely large samples because the experimentally measured upper
critical field is approximately the largest for the monocrystals aligned along $x$ and $y$ axes. Moreover, the boundaries between nematic domains in FeSe are also oriented mostly along the main $x$ or $y$ axes. Therefore, the orthorhombic anisotropy within each nematic domain results to tetragonal modulation even in large-size multi-domain samples. 

In Sec. \ref{SecTetraHc2} we evaluated the effect of three different possible mechanisms of $H_{c2}(\phi)$ tetragonal anisotropy, namely, due to orthorhombic anisotropy of (i) electronic dispersion, (ii) of order parameter, and (iii) of boundary for each nematic domain. All these mechanisms are analyzed in terms of Ginzburg-Landau theory, because $H_{c2}$ corresponds to vanishing of SC order parameter. We estimated both the values and shapes of corresponding angular dependence of $H_{c2} (\phi )$ for all these effects. This analysis of  $H_{c2} (\phi )$  shape and its comparison with our experiment suggests that only the third scenario of the influence nematic domain walls may quantitatively explain the observed effect.

The anisotropy of electronic dispersion within each nematic domain and the corresponding orthorhombic anisotropy of effective-mass tensor is rather small, as follows from the experiments in detwinned FeSe crystals \cite{CondAnisFeSePRL2016}. 
Hence, the first mechanism is definitely insufficient to explain the observed tetragonal $H_{c2}$ anisotropy, as we show in Sec. \ref{SecDispersionScenario}. 

In Sec. \ref{SecOrderParameterScenario} we show that the second mechanism also requires a rather large order-parameter anisotropy to explain the observed amplitude of $H_{c2} (\phi )$ modulation. Theoretically the latter may appear from the superposition of $s_{+-}$ and $s_{++}$ pairing \cite{Hirschfeld2011,Bang2017} and is not excluded, although being suppressed by disorder. However, the observed shape of $H_{c2} (\phi )$ modulation with sharp rather than rounded maxima suggests that both electron-dispersion and order-parameter anisotropies cannot explain our experimental data. Both these scenarios result to very smooth rounded $H_{c2} (\phi )$ maxima, as shown in Figs. \ref{FigH1},
\ref{FigHtetr}. This contradicts the experimentally observed sharp $H_{c2} (\phi )$ maxima along the main axes, shown in Figs.  \ref{FigHc2Exp}c,d. 

 In Sec. \ref{SecDomainScenario} we show, that the observed  $H_{c2} (\phi )$ dependence in FeSe can be explained and quantitatively described by spatial inhomogeneity in form of orthogonal nematic domains due to the suppression of SC order parameter on the boundaries between these domains. The observed sharp  $H_{c2} (\phi )$ maxima naturally appear in this scenario (see Figs. \ref{FigHc2Calc} and \ref{FigHc2CalcTetra}). For the large amplitude of the resulting tetragonal $H_{c2} (\phi )$ modulation the domain width must be comparable or less than the magnetic penetration depth $\lambda$. This condition is fulfilled in FeSe, where $\lambda_{ab} \left( 0\right) \approx 450$nm \cite{Hc1FeSe2013,Hc1Pudalov2015}. Such an inhomogeneous domain structure also agrees with various STM measurements \cite{FeSeTBPRL2012,FeSeTBPRB2015,FeSeTBSciRep2017,FeSeTBNatComm2021}. Hence, we conclude that the observed tetragonal $H_{c2} $ anisotropy in the basal plane of FeSe twinned crystals is mainly due to boundary effects between the domain walls. This provides an independent source of experimental information about the domain structure in FeSe. 

\begin{acknowledgments}
	P.D.G. acknowledges the RSF grant No. 26-12-00345. 
\end{acknowledgments}

\section*{Data availability}
The data that support the findings of this article are available
from the authors upon reasonable request.

\appendix

\section{Anisotropy of electron conductivity}

The general form of the electron dispersion in Q2D \ compounds with
monoclinic or higher crystal symmetry can be expressed as the Fourier series
in cylindrical coordinates:%
\begin{equation}
\varepsilon \left( \mathbf{k}\right) =\sum_{\nu \geq 0,\mu =\text{even}%
}\epsilon _{\mu \nu }\left( k\right) \cos \left( \nu k_{z}c^{\ast }\right)
\cos \left( \mu \phi +\phi _{\mu \nu }\right) ,  \label{DispGen}
\end{equation}%
where the integers $\nu ,\mu \geq 0,$ the electron momentum $\mathbf{k}%
=\left( k_{x,}k_{y},k_{z}\right) $ (we put $\hbar =1$), $c^{\ast }$ is the
interlayer lattice constant, $k=\sqrt{k_{x}^{2}+k_{y}^{2}}$ is the absolute
value of the in-plane momentum and $\phi =\arctan \left( k_{y}/k_{x}\right) $
is the azimuth angle of electron momentum. Usually, it is sufficient to keep
only the first few terms in the infinite series (\ref{DispGen}). If the
interlayer transfer integral of conducting electrons $t_{z}\left( \phi
\right) \sim \epsilon _{01}$ is much smaller than the in-plane Fermi energy $%
\epsilon _{00}$, the tight-binding approximation can be used, and one keeps
only the terms with $\nu =0$ and $\nu =1$:%
\begin{equation}
\varepsilon \left( \mathbf{k}\right) =\varepsilon \left( k,\phi \right)
-2t_{z}\left( \phi \right) \cos (k_{z}c^{\ast }).  \label{e1}
\end{equation}%
The FS given by the equation $\varepsilon \left( \mathbf{k}\right) =E_{F}$
is a warped cylinder in Q2D compounds.\footnote{Eqs. (\ref{DispGen}) and (\ref{e1}) have been used as an
	input model to study the Fermi-surface geometry in Q2D metals from the
	angular dependence of magnetorestance and of MQO frequencies.}

If we take the momentum-independent isotropic mean-free time $\tau $, approximately valid for electron scattering on short-range impurities or short-wavelength phonons, the metallic conductivity $\sigma _{ii}$ along $i$-th direction in the $\tau $-approximation at zero
temperature, according to Sec. 3.3 of Ref. \cite{Abrikosov1988Fundamentals}, is given by the integral over the square of electron velocity $%
\mathbf{v}_{i}$:
\begin{equation}
\sigma _{ii}=e^{2}\tau \int \frac{d^{3}\mathbf{k}}{\left( 2\pi \right) ^{3}}%
\mathbf{~v}_{i}^{2}\mathbf{\,}\delta \left[ \varepsilon \left( \mathbf{k}%
\right) -E_{F}\right] .  \label{s1}
\end{equation}%
At finite temperature the delta-function $\delta \left[ \varepsilon \left( \mathbf{k}\right)
-E_{F}\right] $ must be replaced by the derivative of the Fermi distribution
function $-n_{F}^{\prime }(\varepsilon )=1/\{4T\cosh ^{2}\left[ (\varepsilon
-E_{F})/2T\right] \}$, which negligibly changes the integral \eqref{s1} at $T/E_{F}\ll 1$, 
and we consider zero temperature for simplicity. The temperature dependence of conductivity 
\eqref{s1} mainly comes from the renormalization of $\tau (T)$ due to electron scattering 
by thermal excitations \cite{Abrikosov1988Fundamentals}, mainly, phonons. 
However, this mean-free time $\tau $ is usually isotropic, being mainly determined by
short-range scatterers, such as screened impurities or short-wave-length phonons. 
The anisotropy of $\tau $ may come from the so-called hot spots on the Fermi surface, 
where the scattering by fluctuations (e.g., of a charge or spin-density wave) is enhanced. 
Nematic electronic correlations in FeSe domains may also result to some anisotropy of $\tau $
\cite{CondAnisFeSePRL2016,Bohmer2022,Bartlett2021,UnderstandingNematicity2026}.

In quasi-2D metals, where 
$\sigma _{zz}\ll \sigma _{xx}$, the integral (\ref{s1}) for the in-plane
conductivity components simplifies, because in the lowest order in the
interlayer transfer integral $t_{z}$ the integration over $k_{z}$ gives $%
2\pi /d$, where $d$ is the interlayer distance. Then in the cylindrical
coordinates we obtain for the in-plane conductivity the following expression
\begin{eqnarray}
\sigma _{ii} &=&\frac{e^{2}\tau }{d}\int_{0}^{\infty }\frac{kdk}{\left( 2\pi
\right) ^{2}}\int_{0}^{2\pi }d\phi \mathbf{~v}_{i}^{2}\mathbf{\,}\delta %
\left[ \varepsilon \left( k,\phi \right) -E_{F}\right]  \nonumber  \label{s2}
\\
&=&\frac{e^{2}\tau }{\left( 2\pi \right) ^{2}d}\int_{0}^{2\pi }d\phi \left. 
\frac{k\mathbf{~v}_{i}^{2}\mathbf{\,}}{\partial \varepsilon \left( k,\phi
\right) /\partial k}\right\vert _{k=k_{F}\left( \phi \right) }.  \label{s2m}
\end{eqnarray}

\subsection{Parabolic (elliptic) electron dispersion}
\label{Parabolic}

For the elliptic in-plane dispersion 
\begin{equation}
\varepsilon \left( k_{x},k_{y}\right) \equiv
k_{x}^{2}/2m_{x}+k_{y}^{2}/2m_{y}=\varepsilon \left( k\right) \left[ 1-\beta
\cos 2\phi \right] ,  \label{Eelliptic}
\end{equation}%
where $\varepsilon \left( k\right) =k^{2}/2m,$ $%
k^{2}=k_{x}^{2}+k_{y}^{2},~k_{x}=k\cos \phi ,~m\equiv 2m_{x}m_{y}/\left(
m_{x}+m_{y}\right) $ and $\beta \equiv \left( m_{x}-m_{y}\right) /\left(
m_{x}+m_{y}\right) $. The Fermi surface is given by the following angular
dependence of the Fermi momentum 
\begin{equation}
k_{F}\left( \phi \right) =\sqrt{2mE_{F}/\left[ 1-\beta \cos 2\phi \right] },
\label{kF}
\end{equation}%
and the maximal and minimal values of the Fermi momentum are 
\[
k_{Fx}=\sqrt{2mE_{F}/\left( 1-\beta \right) },~k_{Fy}=\sqrt{2mE_{F}/\left(
1+\beta \right) }. 
\]%
The mass ratio $m_{x}/m_{y}=\left( 1+\beta \right) /\left( 1-\beta \right) $%
, and the masses along $x$ and $y$ axes are 
\begin{equation}
m_{x}=m/\left( 1-\beta \right) ;~m_{y}=m/\left( 1+\beta \right) .
\label{mxmy}
\end{equation}

The electron velocity components $\mathbf{v}_{i}=\boldsymbol{\nabla }_{%
\mathbf{k}}\varepsilon \left( \mathbf{k}\right) $\ at the Fermi surface for
the parabolic elliptic dispersion (\ref{Eelliptic}) are given by%
\begin{equation}
v_{x}=k_{x}/m_{x}=\cos \phi \left( 1-\beta \right) k/m;  \label{vx}
\end{equation}%
\begin{equation}
v_{y}=k_{y}/m_{y}=\sin \phi \left( 1+\beta \right) k/m.  \label{vy}
\end{equation}%
Substituting this to Eq. (\ref{s2m}) and using 
\begin{equation}
\partial \varepsilon \left( k,\phi \right) /\partial k|_{k=k_{F}\left( \phi
\right) }=\left[ 1-\beta \cos 2\phi \right] k_{F}\left( \phi \right) /m
\label{de}
\end{equation}
we obtain the conductivity components%
\[
\sigma _{xx}=\frac{e^{2}\tau \left( 1-\beta \right) ^{2}}{\left( 2\pi
\right) ^{2}md}\int_{0}^{2\pi }d\phi \left. \frac{k^{2}\mathbf{~}\cos
^{2}\phi \mathbf{\,}}{1-\beta \cos 2\phi }\right\vert _{k=k_{F}\left( \phi
\right) } ;
\]%
\[
\sigma _{yy}=\frac{e^{2}\tau \left( 1+\beta \right) ^{2}}{\left( 2\pi
\right) ^{2}md}\int_{0}^{2\pi }d\phi \left. \frac{k^{2}\mathbf{~}\sin
^{2}\phi \mathbf{\,}}{1-\beta \cos 2\phi }\right\vert _{k=k_{F}\left( \phi
\right) } .
\]%
Now substituting the explicit formula (\ref{kF}) for $k_{F}\left( \phi
\right) $, taking the integrals over $\phi $ and restoring the Plank's
constant $\hbar $ we obtain the diagonal components of conductivity tensor 
\begin{eqnarray}
\sigma _{xx} &=&\frac{e^{2}\tau \left( 1-\beta \right) ^{2}}{\left( 2\pi
\right) ^{2}\hbar ^{2}d}\int_{0}^{2\pi }\frac{d\phi ~2E_{F}\cos ^{2}\phi 
\mathbf{\,}}{\left( 1-\beta \cos 2\phi \right) ^{2}}  \nonumber \\
&=&\frac{e^{2}\tau E_{F}}{2\pi \hbar ^{2}d}\sqrt{\frac{1-\beta }{1+\beta }}
\label{sxp}
\end{eqnarray}%
and%
\begin{eqnarray}
\sigma _{yy} &=&\frac{e^{2}\tau \left( 1+\beta \right) ^{2}}{\left( 2\pi
\right) ^{2}\hbar ^{2}d}\int_{0}^{2\pi }\frac{d\phi ~2E_{F}\sin ^{2}\phi 
\mathbf{\,}}{\left( 1-\beta \cos 2\phi \right) ^{2}}  \nonumber \\
&=&\frac{e^{2}\tau E_{F}}{2\pi \hbar ^{2}d}\sqrt{\frac{1+\beta }{1-\beta }}.
\label{syp}
\end{eqnarray}%
Then, in an electric field $\boldsymbol{E}=E_{0}\left( \cos \varphi ,\sin
\varphi \right) $ the current $\boldsymbol{j}=\left( j_{x},j_{y}\right) $ is
given by 
\begin{equation}
\boldsymbol{j}=\frac{e^{2}\tau E_{F}E_{0}}{2\pi \hbar ^{2}d\sqrt{1-\beta ^{2}%
}}\left( 
\begin{array}{c}
\left( 1-\beta \right) \cos \varphi \\ 
\left( 1+\beta \right) \sin \varphi%
\end{array}%
\right) .  \label{j0}
\end{equation}%
The angular $\varphi $-dependence of this current has an orthorombic
symmetry.

\subsection{Conductivity in heterogeneous media with components of different
orientation}
\label{CondAnis}

Consider a heterogeneous or polycrystalline compound, which consists of
monocrystals of size $\sim 1\mu m$ with two different orientation, rotated
by $90^{\circ }$. In terms of the notations in previous section, they differ
by the sign of $\beta $. The current flows through all parts (or
monocrystals), which have unknown non-ideal boundaries, which makes the
exact solution of this electrostatic problem very difficult. There are two
limiting ways to describe effective conductivity in such media: (i) when the
conductivity or current is averaged, i.e. parallel or shunt connection, and
(ii) when the resistance is averaged, i.e. series connection. For $\beta \ll
1$ these two types of connection give the same results in the first order in 
$\beta $. For parabolic electron dispersion in Eq. (\ref%
{Eelliptic}), by averaging either the current 
or resistivity, we do not get a
tetragonal symmetry of the resulting angular dependence of effective
current. Thus, if the current is averaged (parallel connection), the
effective current is given by the sum of expressions in Eq. (\ref{j0}) with
opposite signs of $\beta $: 
\begin{equation}
\boldsymbol{j}^{eff}=\frac{\boldsymbol{j}\left( \beta \right) +\boldsymbol{j}%
\left( -\beta \right) }{2}=\frac{e^{2}\tau E_{F}E_{0}}{2\pi \hbar ^{2}d\sqrt{%
1-\beta ^{2}}}\left( 
\begin{array}{c}
\cos \varphi \\ 
\sin \varphi%
\end{array}%
\right) .  \label{jeffSum}
\end{equation}%
The angular dependence of the current absolute value in Eq. (\ref{jeffSum})
is isotropic, i.e. it does not have a tetragonal modulation. The absence of
this tetragonal modulation in the angular dependence of the current absolute
value of such heterogeneous material is a consequence of our description in
terms of an effective conductivity tensor. Eq. (\ref{jeffSum}) is equivalent
to the effective conductivity tensor 
\[
\mathbf{\sigma }_{parallel}^{eff}=\frac{1}{2}\left( 
\begin{array}{cc}
\sigma _{xx}+\sigma _{yy} & 0 \\ 
0 & \sigma _{xx}+\sigma _{yy}%
\end{array}%
\right) , 
\]%
while considering series connection of the pieces of different orientation
is equivalent to the resistivity tensor 
\[
\mathbf{\rho }_{\text{series}}^{eff}=\frac{1}{2}\left( 
\begin{array}{cc}
\rho _{xx}+\rho _{yy} & 0 \\ 
0 & \rho _{xx}+\rho _{yy}%
\end{array}%
\right) , 
\]%
where $\rho _{xx}=1/\sigma _{xx}$ and $\rho _{yy}=1/\sigma _{yy}$, and $%
\mathbf{\sigma }_{\text{series}}^{eff}=(\mathbf{\rho }_{\text{series}%
}^{eff})^{-1}$. However, for any conductivity tensor only orthorombic but
not tetragonal modulation in the angular dependence of the current absolute
value is possible. Therefore, considering a more general nonparabolic
electron dispersion does not produce such teragonal modulation either.
Hence, to explain the observed tetragonal angular modulation of conductivity 
in FeSe a more detailed study of such heterogeneos
media is required, including the boundary effects.

\bibliography{Refs.bib}

@article{Zhou2020singular,
  author    = {Zhou, Rui and Scherer, Daniel D. and Mayaffre, Hadrien and Toulemonde, Pierre and Ma, Mingwei and Li, Yuan and Andersen, Brian M. and Julien, Marc-Henri},
  title     = {Singular magnetic anisotropy in the nematic phase of FeSe},
  journal   = {npj Quantum Materials},
  year      = {2020},
  volume    = {5},
  number    = {1},
  pages     = {93},
  month     = {Dec},
  doi       = {10.1038/s41535-020-00295-1},
  url       = {https://doi.org/10.1038/s41535-020-00295-1}
}

@article{occhialini2023spontaneous,
  author   = {Occhialini, Connor A. and Sanchez, Joshua J. and Song, Qian and Fabbris, Gilberto and Choi, Yongseong and Kim, Jong-Woo and Ryan, Philip J. and Comin, Riccardo},
  title    = {Spontaneous orbital polarization in the nematic phase of {FeSe}},
  journal  = {Nature Materials},
  year     = {2023},
  volume   = {22},
  number   = {8},
  pages    = {985--991},
  month    = {aug},
  doi      = {10.1038/s41563-023-01585-2},
  url      = {https://doi.org/10.1038/s41563-023-01585-2},
  issn     = {1476-4660}
}

@article{chinotti2017optical,
  title={Optical anisotropy in the electronic nematic phase of {FeSe}},
  author={Chinotti, Manuel and Pal, Anirban and Degiorgi, Leonardo and B{\"o}hmer, Anna E and Canfield, Paul C},
  journal={Physical Review B},
  volume={96},
  number={12},
  pages={121112},
  year={2017},  
  month = {Sep},
  publisher = {American Physical Society},
  doi = {10.1103/PhysRevB.96.121112},
  url = {https://link.aps.org/doi/10.1103/PhysRevB.96.121112}
}

@article{zhang2012symmetry,
  title={Symmetry breaking via orbital-dependent reconstruction of electronic structure in detwinned {NaFeAs}},
  author = {Zhang, Y. and He, C. and Ye, Z. R. and Jiang, J. and Chen, F. and Xu, M. and Ge, Q. Q. and Xie, B. P. and Wei, J. and Aeschlimann, M. and Cui, X. Y. and Shi, M. and Hu, J. P. and Feng, D. L.},
  journal = {Phys. Rev. B},
  volume = {85},
  issue = {8},
  pages = {085121},
  numpages = {12},
  year = {2012},
  month = {Feb},
  publisher = {American Physical Society},
  doi = {10.1103/PhysRevB.85.085121},
  url = {https://link.aps.org/doi/10.1103/PhysRevB.85.085121}
}

@article{yu2021observation,
doi = {10.1088/0256-307X/38/9/097401},
url = {https://doi.org/10.1088/0256-307X/38/9/097401},
  title={Observation of a Ubiquitous ($\pi,\pi$)-Type Nematic Superconducting Order in the Whole Superconducting Dome of Ultra-Thin {BaFe$_{2-x}$Ni$_x$As$_2$} Single Crystals},
author = {Dong, Yu and Lv, Yangyang and Xu, Zuyu and Abdel-Hafiez, M. and Vasiliev, A. N. and Zhu, Haipeng and Wang, Junfeng and Li, Liang and Tian, Wanghao and Chen, Wei and Bao, Song and Wang, Jinghui and Wu, Yueshen and Huang, Yulong and Li, Shiliang and Yuan, Jie and Jin, Kui and Zhang, Labao and Wang, Huabing and Yu, Shun-Li and Wen, Jinsheng and Li, Jian-Xin and Li, Jun and Wu, Peiheng},
  journal={Chin. Phys. Lett.},
  volume={38},
  number={9},
  pages={097401--097401},
  year={2021}
}

@article{xiang2021twofold,
  title={Twofold symmetry of c-axis resistivity in topological kagome superconductor {CsV$_3$Sb$_5$} with in-plane rotating magnetic field},
  author={Xiang, Ying and Li, Qing and Li, Yongkai and Xie, Wei and Yang, Huan and Wang, Zhiwei and Yao, Yugui and Wen, Hai-Hu},
  journal={Nature communications},
  volume={12},
  number={1},
  pages={6727},
  year={2021},
  publisher={Nature Publishing Group UK London},
  doi={10.1038/s41467-021-27084-z}
}

@article{kostylev2020uniaxial,
  title={Uniaxial-strain control of nematic superconductivity in {Sr$_x$Bi$_2$Se$_3$}},
  author={Kostylev, Ivan and Yonezawa, Shingo and Wang, Zhiwei and Ando, Yoichi and Maeno, Yoshiteru},
  journal={Nature communications},
  volume={11},
  number={1},
  pages={4152},
  year={2020},
  publisher={Nature Publishing Group UK London},
  doi={10.1038/s41467-020-17913-y}
}

@article{cao2021nematicity,
  title={Nematicity and competing orders in superconducting magic-angle graphene},
  author={Cao, Yuan and Rodan-Legrain, Daniel and Park, Jeong Min and Yuan, Noah FQ and Watanabe, Kenji and Taniguchi, Takashi and Fernandes, Rafael M and Fu, Liang and Jarillo-Herrero, Pablo},
  journal={science},
  volume={372},
  number={6539},
  pages={264--271},
  year={2021},
  publisher={American Association for the Advancement of Science},
  doi={10.1126/science.abc2836}
}

@article{pan2016rotational,
  title={Rotational symmetry breaking in the topological superconductor {SrxBi2Se3} probed by upper-critical field experiments},
  author={Pan, Y and Nikitin, AM and Araizi, GK and Huang, YK and Matsushita, Y and Naka, T and De Visser, A},
  journal={Scientific reports},
  volume={6},
  number={1},
  pages={28632},
  year={2016},
  publisher={Nature Publishing Group},
  doi={10.1038/srep28632}
}

@article{venderbos2016identification,
  title = {Identification of nematic superconductivity from the upper critical field},
  author = {Venderbos, J\"orn W. F. and Kozii, Vladyslav and Fu, Liang},
  journal = {Phys. Rev. B},
  volume = {94},
  issue = {9},
  pages = {094522},
  numpages = {7},
  year = {2016},
  month = {Sep},
  publisher = {American Physical Society},
  doi = {10.1103/PhysRevB.94.094522},
  url = {https://link.aps.org/doi/10.1103/PhysRevB.94.094522}
}

@article{PhysRevB.53.15688,
  title = {Effect of interfacial bonding on the structural and vibrational properties of InAs/GaSb superlattices},
  author = {Herres, N. and Fuchs, F. and Schmitz, J. and Pavlov, K. M. and Wagner, J. and Ralston, J. D. and Koidl, P. and Gadaleta, C. and Scamarcio, G.},
  journal = {Phys. Rev. B},
  volume = {53},
  issue = {23},
  pages = {15688--15705},
  numpages = {0},
  year = {1996},
  month = {Jun},
  publisher = {American Physical Society},
  doi = {10.1103/PhysRevB.53.15688},
  url = {https://link.aps.org/doi/10.1103/PhysRevB.53.15688}
}

@article{Venezian1994R,
    author = {Venezian, Giulio},
    title = "{On the resistance between two points on a grid}",
    journal = {American Journal of Physics},
    volume = {62},
    number = {11},
    pages = {1000-1004},
    year = {1994},
    month = {11},
    issn = {0002-9505},
    doi = {10.1119/1.17696},
    url = {https://doi.org/10.1119/1.17696},
    eprint = {https://pubs.aip.org/aapt/ajp/article-pdf/62/11/1000/11816228/1000\_1\_online.pdf},
}

@article{Atkinson1999R,
    author = {Atkinson, D. and van Steenwijk, F. J.},
    title = "{Infinite resistive lattices}",
    journal = {American Journal of Physics},
    volume = {67},
    number = {6},
    pages = {486-492},
    year = {1999},
    month = {06},
    issn = {0002-9505},
    doi = {10.1119/1.19311},
    url = {https://doi.org/10.1119/1.19311},
    eprint = {https://pubs.aip.org/aapt/ajp/article-pdf/67/6/486/7529301/486\_1\_online.pdf},
}

@misc{Asad2009R,
      title={On the resistance of an Infinite Square Network of Identical Resistors- Theoretical and Experimental Comparison}, 
      author={J. H. Asad and A. J. Sakaji and R. S. Hijjawi and J. M. Khalifeh},
      year={2009},
      eprint={0904.0514},
      archivePrefix={arXiv},
      primaryClass={physics.gen-ph}
}

@article{Spivak2021R,
  author = {Spivak-Lavrov Igor},
  title = {About Calculation the Resistance of Two-dimensional Infinite Grid Systems},
  journal = {Journal of Electrical and Electronic Engineering},
  volume = {9},
  number = {6},
  pages = {194-199},
  year = {2021},
  doi = {10.11648/j.jeee.20210906.13},
  url = {https://doi.org/10.11648/j.jeee.20210906.13}
}

@ARTICLE{Bairamkulov2019,
  author={Bairamkulov, Rassul and Friedman, Eby G.},
  journal={IEEE Transactions on Circuits and Systems I: Regular Papers}, 
  title={Effective Resistance of Two-Dimensional Truncated Infinite Mesh Structures}, 
  year={2019},
  volume={66},
  number={11},
  pages={4368-4376},
  doi={10.1109/TCSI.2019.2933749}}

@ARTICLE{Bairamkulov2020,
  author={Bairamkulov, Rassul and Friedman, Eby G.},
  journal={IEEE Transactions on Circuits and Systems I: Regular Papers}, 
  title={Effective Resistance of Finite Two-Dimensional Grids Based on Infinity Mirror Technique}, 
  year={2020},
  volume={67},
  number={9},
  pages={3224-3233},
  doi={10.1109/TCSI.2020.2985652}}

@article{Grigoriev2023FeSe,
	title        = {Inhomogeneous Superconductivity Onset in {FeSe} Studied by Transport Properties},
	author       = {Grigoriev, Pavel D. and Kochev, Vladislav D. and Orlov, Andrey P. and Frolov, Aleksei V. and Sinchenko, Alexander A.},
	year         = 2023,
	journal      = {Materials},
	volume       = 16,
	number       = 5,
	doi          = {10.3390/ma16051840},
	issn         = {1996-1944},
	url          = {https://www.mdpi.com/1996-1944/16/5/1840},
	article-number = 1840,
	pubmedid     = 36902961
}

@article{Essam_2009,
doi = {10.1088/1751-8113/42/2/025205},
url = {https://dx.doi.org/10.1088/1751-8113/42/2/025205},
year = {2008},
month = {dec},
publisher = {},
volume = {42},
number = {2},
pages = {025205},
author = {J W Essam and F Y Wu},
title = {The exact evaluation of the corner-to-corner resistance of an M × N resistor network: asymptotic expansion},
journal = {Journal of Physics A: Mathematical and Theoretical}
}

@article{Wu_2004,
doi = {10.1088/0305-4470/37/26/004},
url = {https://dx.doi.org/10.1088/0305-4470/37/26/004},
year = {2004},
month = {jun},
publisher = {},
volume = {37},
number = {26},
pages = {6653},
author = {F Y Wu},
title = {Theory of resistor networks: the two-point resistance},
journal = {Journal of Physics A: Mathematical and General}
}

@article{Tinkham1963,
  title = {Effect of Fluxoid Quantization on Transitions of Superconducting Films},
  author = {Tinkham, M.},
  journal = {Phys. Rev.},
  volume = {129},
  issue = {6},
  pages = {2413--2422},
  numpages = {0},
  year = {1963},
  month = {Mar},
  publisher = {American Physical Society},
  doi = {10.1103/PhysRev.129.2413},
  url = {https://link.aps.org/doi/10.1103/PhysRev.129.2413}
}

@article{Hc1FeSe2013,
  title = {{Temperature dependence of lower critical field ${H}_{c1}(T)$ shows nodeless superconductivity in FeSe}},
  author = {Abdel-Hafiez, M. and Ge, J. and Vasiliev, A. N. and Chareev, D. A. and Van de Vondel, J. and Moshchalkov, V. V. and Silhanek, A. V.},
  journal = {Phys. Rev. B},
  volume = {88},
  issue = {17},
  pages = {174512},
  numpages = {7},
  year = {2013},
  month = {Nov},
  publisher = {American Physical Society},
  doi = {10.1103/PhysRevB.88.174512},
  url = {https://link.aps.org/doi/10.1103/PhysRevB.88.174512}
}

@article{Hc1Pudalov2015,
  title = {Superconducting properties of sulfur-doped iron selenide},
  author = {Abdel-Hafiez, Mahmoud and Zhang, Yuan-Yuan and Cao, Zi-Yu and Duan, Chun-Gang and Karapetrov, G. and Pudalov, V. M. and Vlasenko, V. A. and Sadakov, A. V. and Knyazev, D. A. and Romanova, T. A. and Chareev, D. A. and Volkova, O. S. and Vasiliev, A. N. and Chen, Xiao-Jia},
  journal = {Phys. Rev. B},
  volume = {91},
  issue = {16},
  pages = {165109},
  numpages = {12},
  year = {2015},
  month = {Apr},
  publisher = {American Physical Society},
  doi = {10.1103/PhysRevB.91.165109},
  url = {https://link.aps.org/doi/10.1103/PhysRevB.91.165109}
}

@article{ZhitomirskyPRB2004,
  title = {Ginzburg-Landau theory of vortices in a multigap superconductor},
  author = {Zhitomirsky, M. E. and Dao, V.-H.},
  journal = {Phys. Rev. B},
  volume = {69},
  issue = {5},
  pages = {054508},
  numpages = {11},
  year = {2004},
  month = {Feb},
  publisher = {American Physical Society},
  doi = {10.1103/PhysRevB.69.054508},
  url = {https://link.aps.org/doi/10.1103/PhysRevB.69.054508}
}

@article{GurevichReview2007,
title = {Limits of the upper critical field in dirty two-gap superconductors},
journal = {Physica C: Superconductivity},
volume = {456},
number = {1},
pages = {160-169},
year = {2007},
note = {Recent Advances in MgB2 Research},
issn = {0921-4534},
doi = {https://doi.org/10.1016/j.physc.2007.01.008},
url = {https://www.sciencedirect.com/science/article/pii/S0921453407000111},
author = {A. Gurevich}
}

@book{Tinkham,
	title        = {Introduction to superconductivity},
	author       = {Tinkham, Michael},
	year         = 1996,
	publisher    = {McGraw-Hill, Inc.},
	address      = {New York},
	series       = {International series in pure and applied physics},
	isbn         = {978-0070648784},
	edition      = 2
}

@BOOK{Abrikosov1988Fundamentals,
	author = {Abrikosov, A. A.},
	title = {{Fundamentals of the theory of metals}},
	publisher = {North-Holland Sole distributors for the USA and Canada, Elsevier Science Pub. Co},
	year = {1988},
	address = {Amsterdam New York, NY, USA},
	isbn = {978-0444870957}
 }

@BOOK{Mahan,
	author = {Mahan, Gerald D.},
	title = {{Many-Particle Physics {$\vert$} SpringerLink}},
	year = {2000},
	isbn = {978-1-4419-3339-3},
	publisher = {Springer, Boston, MA},
	doi = {10.1007/978-1-4757-5714-9}
}

@article{FFLOFF,
  title = {Superconductivity in a Strong Spin-Exchange Field},
  author = {Fulde, Peter and Ferrell, Richard A.},
  journal = {Phys. Rev.},
  volume = {135},
  issue = {3A},
  pages = {A550--A563},
  numpages = {0},
  year = {1964},
  month = {Aug},
  publisher = {American Physical Society},
  doi = {10.1103/PhysRev.135.A550},
  url = {https://link.aps.org/doi/10.1103/PhysRev.135.A550}
}

@article{FFLOLO,
  title = {Nonuniform state of superconductors},
  author = {Larkin, A. I. and Ovchinnikov, Yu. N.},
  journal = {Sov. Phys. JETP},
  volume = {20},
  pages = {762},
  year = {1965}
}

@article{Melik,
  title = {Microscopic Derivation of the Ginzburg-Landau Equations for an Anisotropic Superconductor},
  author = {Gor'kov, L.P. and Melik-Barkhudarov, T.K.},
  journal = {Sov. Phys. JETP},
  volume = {18},
  pages = {1031},
  year = {1963},
url = {https://jetp.ras.ru/cgi-bin/e/index/e/18/4/p1031?a=list}
}

@article{Glazman1987,
  title = {Angular dependence of the critical field of superconducting superlattices: theory},
  author = {Glazman,  L.I.},
  journal = {Sov. Phys. JETP},
  volume = {66},
  pages = {780},
  year = {1987},
  url = {https://www.jetp.ras.ru/cgi-bin/e/index/e/66/4/p780?a=list}
}

@article{Koshelev1989,
  title = {Upper critical superconductivity field at a twin boundary},
  author = {Koshelev,  A.E.},
  journal = {Sov. Phys. JETP},
  volume = {68},
  pages = {1075},
  year = {1989},
  url = {https://www.jetp.ras.ru/cgi-bin/r/index/e/68/5/p1075?a=list}
}

@article{Takahashi1986,
  title = {Theory of the upper critical field of superconducting superlattices},
  author = {Takahashi, S. and Tachiki, M.},
  journal = {Phys. Rev. B},
  volume = {33},
  issue = {7},
  pages = {4620--4631},
  numpages = {0},
  year = {1986},
  month = {Apr},
  publisher = {American Physical Society},
  doi = {10.1103/PhysRevB.33.4620},
  url = {https://link.aps.org/doi/10.1103/PhysRevB.33.4620}
}

@article{Burlachkov1990,
title = {{Twin boundaries and upper critical field {Hc2 in Y-Ba-Cu-O} monocrystal}},
journal = {Physica C: Superconductivity},
volume = {166},
number = {1},
pages = {75-78},
year = {1990},
issn = {0921-4534},
doi = {https://doi.org/10.1016/0921-4534(90)90555-S},
url = {https://www.sciencedirect.com/science/article/pii/092145349090555S},
author = {L.I. Burlachkov and L.I. Glazman}
}

@article{FeSeTBNatComm2021,
  author = {Bu, Kunliang and Zhang, Wenhao and Fei, Ying and Zheng, Yuan and Ai, Fangzhou and Wu, Zongxiu and Wang, Qisi and Wo, Hongliang and Zhao, Jun and Yin, Yi},
  year = {2021},
  month = {3},
  day = {2},
  title = {Observation of an electronic order along [110] direction in {FeSe}},
  journal = {Nature Communications},
  volume = {12},
  number = {1},
  pages = {1385},
  issn = {2041-1723},
  doi = {10.1038/s41467-021-21318-w},
  url = {https://doi.org/10.1038/s41467-021-21318-w}
}

@article{FeSeTBSciRep2017,
  author = {Jiao, Lin and Huang, Chien-Lung and Rößler, Sahana and Koz, Cevriye and Rößler, Ulrich K. and Schwarz, Ulrich and Wirth, Steffen},
  year = {2017},
  month = {3},
  day = {7},
  title = {Superconducting gap structure of {FeSe}},
  journal = {Scientific Reports},
  volume = {7},
  number = {1},
  pages = {44024},
  issn = {2045-2322},
  doi = {10.1038/srep44024},
  url = {https://doi.org/10.1038/srep44024}
}

@article{FeSeTBPRB2015,
  title = {Evolution of the superconducting properties in {${\mathrm{FeSe}}_{1\ensuremath{-}x}{\mathrm{S}}_{x}$}},
  author = {Moore, S. A. and Curtis, J. L. and Di Giorgio, C. and Lechner, E. and Abdel-Hafiez, M. and Volkova, O. S. and Vasiliev, A. N. and Chareev, D. A. and Karapetrov, G. and Iavarone, M.},
  journal = {Phys. Rev. B},
  volume = {92},
  issue = {23},
  pages = {235113},
  numpages = {8},
  year = {2015},
  month = {Dec},
  publisher = {American Physical Society},
  doi = {10.1103/PhysRevB.92.235113},
  url = {https://link.aps.org/doi/10.1103/PhysRevB.92.235113}
}

@article{FeSeTBPRL2012,
  title = {Suppression of Superconductivity by Twin Boundaries in {FeSe}},
  author = {Song, Can-Li and Wang, Yi-Lin and Jiang, Ye-Ping and Wang, Lili and He, Ke and Chen, Xi and Hoffman, Jennifer E. and Ma, Xu-Cun and Xue, Qi-Kun},
  journal = {Phys. Rev. Lett.},
  volume = {109},
  issue = {13},
  pages = {137004},
  numpages = {5},
  year = {2012},
  month = {Sep},
  publisher = {American Physical Society},
  doi = {10.1103/PhysRevLett.109.137004},
  url = {https://link.aps.org/doi/10.1103/PhysRevLett.109.137004}
}

@article{CondAnisFeSePRL2016,
  title = {Origin of the Resistivity Anisotropy in the Nematic Phase of {FeSe}},
  author = {Tanatar, M. A. and B\"ohmer, A. E. and Timmons, E. I. and Sch\"utt, M. and Drachuck, G. and Taufour, V. and Kothapalli, K. and Kreyssig, A. and Bud'ko, S. L. and Canfield, P. C. and Fernandes, R. M. and Prozorov, R.},
  journal = {Phys. Rev. Lett.},
  volume = {117},
  issue = {12},
  pages = {127001},
  numpages = {6},
  year = {2016},
  month = {Sep},
  publisher = {American Physical Society},
  doi = {10.1103/PhysRevLett.117.127001},
  url = {https://link.aps.org/doi/10.1103/PhysRevLett.117.127001}
}

@article{Bohmer2022,
  author = {Bohmer, Anna E. and Chu, Jiun-Haw and Lederer, Samuel and Yi, Ming},
  title = {Nematicity and nematic fluctuations in iron-based superconductors},
  journal = {Nature Physics},
  year = {2022},
  volume = {18},
  number = {12},
  pages = {1412--1419},
  doi = {10.1038/s41567-022-01833-3},
  issn = {1745-2481},
  url = {https://doi.org/10.1038/s41567-022-01833-3}
}

@article{Bartlett2021,
  title = {Relationship between Transport Anisotropy and Nematicity in {FeSe}},
  author = {Bartlett, Jack M. and Steppke, Alexander and Hosoi, Suguru and Noad, Hilary and Park, Joonbum and Timm, Carsten and Shibauchi, Takasada and Mackenzie, Andrew P. and Hicks, Clifford W.},
  journal = {Phys. Rev. X},
  volume = {11},
  issue = {2},
  pages = {021038},
  numpages = {19},
  year = {2021},
  month = {May},
  publisher = {American Physical Society},
  doi = {10.1103/PhysRevX.11.021038},
  url = {https://link.aps.org/doi/10.1103/PhysRevX.11.021038}
}

@article{UnderstandingNematicity2026,
  title = {Understanding nematicity and band structure of FeSe by first-principles study and tight-binding model},
  author = {Li, Miao-Miao and Jiang, Xiu-Cai and Zhang, Yu-Zhong},
  journal = {Phys. Rev. Res.},
  volume = {8},
  issue = {1},
  pages = {013298},
  numpages = {13},
  year = {2026},
  month = {Mar},
  publisher = {American Physical Society},
  doi = {10.1103/tjzc-cbhr},
  url = {https://link.aps.org/doi/10.1103/tjzc-cbhr}
}

@article{Hirschfeld2011,
doi = {10.1088/0034-4885/74/12/124508},
url = {https://doi.org/10.1088/0034-4885/74/12/124508},
year = {2011},
month = {oct},
publisher = {},
volume = {74},
number = {12},
pages = {124508},
author = {Hirschfeld, P J and Korshunov, M M and Mazin, I I},
title = {Gap symmetry and structure of Fe-based superconductors},
journal = {Reports on Progress in Physics}
}

@article{Bang2017,
doi = {10.1088/1361-648X/aa564b},
url = {https://doi.org/10.1088/1361-648X/aa564b},
year = {2017},
month = {feb},
publisher = {IOP Publishing},
volume = {29},
number = {12},
pages = {123003},
author = {Bang, Yunkyu and Stewart, G R},
title = {Superconducting properties of the s±-wave state: Fe-based superconductors},
journal = {Journal of Physics: Condensed Matter}
}

@article{Chareev2013,
    author = {Chareev, Dmitriy and Osadchii, Evgeniy and Kuzmicheva, Tatiana and Lin, Jiunn-Yuan and Kuzmichev, Svetoslav and Volkova, Olga and Vasiliev, Alexander},
    title = {{Single crystal growth and characterization of tetragonal FeSe$_{1-x}$ superconductors}},
    journal = {CrystEngComm},
    volume = {15},
    number = {10},
    pages = {1989-1993},
    year = {2013},
    month = {03},
    issn = {1466-8033},
    doi = {10.1039/c2ce26857d},
    url = {https://doi.org/10.1039/c2ce26857d},
}

@article{Chareev2016,
  author    = {Chareev, D. A. and Volkova, O. S. and Geringer, N. V. and Koshelev, A. V. and Nekrasov, A. N. and Osadchii, V. O. and Osadchii, E. G. and Filimonova, O. N.},
  title     = {Synthesis of chalcogenide and pnictide crystals in salt melts using a steady-state temperature gradient},
  journal   = {Crystallography Reports},
  year      = {2016},
  volume    = {61},
  number    = {4},
  pages     = {682--691},
  month     = {Jul},
  doi       = {10.1134/S1063774516030068},
  url       = {https://doi.org/10.1134/S1063774516030068}
}

@article{hsu2008superconductivity,
  title={{Superconductivity in the PbO-type structure $\alpha$-FeSe}},
  author={Hsu, Fong-Chi and Luo, Jiu-Yong and Yeh, Kuo-Wei and Chen, Ta-Kun and Huang, Tzu-Wen and Wu, Phillip M and Lee, Yi-Chi and Huang, Yi-Lin and Chu, Yan-Yi and Yan, Der-Chung and others},
  journal={Proceedings of the National Academy of Sciences},
  volume={105},
  number={38},
  pages={14262--14264},
  year={2008},
  publisher={National Acad Sciences},
doi={10.1073/pnas.0807325105 }
}

@article{paglione2010high,
  author    = {Paglione, Johnpierre and Greene, Richard L.},
  title     = {High-temperature superconductivity in iron-based materials},
  journal   = {Nature Physics},
  year      = {2010},
  volume    = {6},
  number    = {9},
  pages     = {645--658},
  month     = {Sep},
  doi       = {10.1038/nphys1759},
  url       = {https://doi.org/10.1038/nphys1759}
}

@article{stewart2011superconductivity,
  title = {Superconductivity in iron compounds},
  author = {Stewart, G. R.},
  journal = {Rev. Mod. Phys.},
  volume = {83},
  issue = {4},
  pages = {1589--1652},
  numpages = {0},
  year = {2011},
  month = {Dec},
  publisher = {American Physical Society},
  doi = {10.1103/RevModPhys.83.1589},
  url = {https://link.aps.org/doi/10.1103/RevModPhys.83.1589}
}

@article{Fernandes2014iron,
  author    = {Fernandes, R. M. and Chubukov, A. V. and Schmalian, J.},
  title     = {What drives nematic order in iron-based superconductors?},
  journal   = {Nature Physics},
  year      = {2014},
  volume    = {10},
  number    = {2},
  pages     = {97--104},
  month     = {Feb},
  doi       = {10.1038/nphys2877},
  url       = {https://doi.org/10.1038/nphys2877}
}

@article{watson2015electronic,
  title = {Emergence of the nematic electronic state in {FeSe}},
  author = {Watson, M. D. and Kim, T. K. and Haghighirad, A. A. and Davies, N. R. and McCollam, A. and Narayanan, A. and Blake, S. F. and Chen, Y. L. and Ghannadzadeh, S. and Schofield, A. J. and Hoesch, M. and Meingast, C. and Wolf, T. and Coldea, A. I.},
  journal = {Phys. Rev. B},
  volume = {91},
  issue = {15},
  pages = {155106},
  numpages = {14},
  year = {2015},
  month = {Apr},
  publisher = {American Physical Society},
  doi = {10.1103/PhysRevB.91.155106},
  url = {https://link.aps.org/doi/10.1103/PhysRevB.91.155106}
}

@article{bohmer2015origin,
  title = {{Origin of the Tetragonal-to-Orthorhombic Phase Transition in FeSe: A Combined Thermodynamic and NMR Study of Nematicity}},
  author = {B\"ohmer, A. E. and Arai, T. and Hardy, F. and Hattori, T. and Iye, T. and Wolf, T. and L\"ohneysen, H. v. and Ishida, K. and Meingast, C.},
  journal = {Phys. Rev. Lett.},
  volume = {114},
  issue = {2},
  pages = {027001},
  numpages = {5},
  year = {2015},
  month = {Jan},
  publisher = {American Physical Society},
  doi = {10.1103/PhysRevLett.114.027001},
  url = {https://link.aps.org/doi/10.1103/PhysRevLett.114.027001}
}

@article{sprau2017discovery,
author = {P. O. Sprau  and A. Kostin  and A. Kreisel  and A. E. Böhmer  and V. Taufour  and P. C. Canfield  and S. Mukherjee  and P. J. Hirschfeld  and B. M. Andersen  and J. C. Séamus Davis },
title = {{Discovery of orbital-selective Cooper pairing in FeSe}},
journal = {Science},
volume = {357},
number = {6346},
pages = {75-80},
year = {2017},
doi = {10.1126/science.aal1575},
URL = {https://www.science.org/doi/abs/10.1126/science.aal1575},
eprint = {https://www.science.org/doi/pdf/10.1126/science.aal1575}}

@article{kasahara2014field,
author = {Shigeru Kasahara  and Tatsuya Watashige  and Tetsuo Hanaguri  and Yuhki Kohsaka  and Takuya Yamashita  and Yusuke Shimoyama  and Yuta Mizukami  and Ryota Endo  and Hiroaki Ikeda  and Kazushi Aoyama  and Taichi Terashima  and Shinya Uji  and Thomas Wolf  and Hilbert von Löhneysen  and Takasada Shibauchi  and Yuji Matsuda },
title = {{Field-induced superconducting phase of FeSe in the BCS-BEC cross-over}},
journal = {Proceedings of the National Academy of Sciences},
volume = {111},
number = {46},
pages = {16309-16313},
year = {2014},
doi = {10.1073/pnas.1413477111},
URL = {https://www.pnas.org/doi/abs/10.1073/pnas.1413477111},
eprint = {https://www.pnas.org/doi/pdf/10.1073/pnas.1413477111}}

@article{bristow2023multiband,
  title = {Multiband description of the upper critical field of bulk {FeSe}},
  author = {Bristow, M. and Gower, A. and Prentice, J. C. A. and Watson, M. D. and Zajicek, Z. and Blundell, S. J. and Haghighirad, A. A. and McCollam, A. and Coldea, A. I.},
  journal = {Phys. Rev. B},
  volume = {108},
  issue = {18},
  pages = {184507},
  numpages = {15},
  year = {2023},
  month = {Nov},
  publisher = {American Physical Society},
  doi = {10.1103/PhysRevB.108.184507},
  url = {https://link.aps.org/doi/10.1103/PhysRevB.108.184507}
}

@article{terashima2022transport,
  title = {{In-plane electronic anisotropy revealed by interlayer resistivity measurements on the iron-based superconductor parent compound CaFeAsF}},
  author = {Terashima, Taichi and Hirose, Hishiro T. and Matsushita, Yoshitaka and Uji, Shinya and Ikeda, Hiroaki and Fuseya, Yuki and Wang, Teng and Mu, Gang},
  journal = {Phys. Rev. B},
  volume = {106},
  issue = {18},
  pages = {184503},
  numpages = {11},
  year = {2022},
  month = {Nov},
  publisher = {American Physical Society},
  doi = {10.1103/PhysRevB.106.184503},
  url = {https://link.aps.org/doi/10.1103/PhysRevB.106.184503}
}

@article{severino2024ginzburg,
  title = {{Ginzburg-Landau approach to the vortex--domain wall interaction in superconductors with nematic order}},
  author = {Severino, R. S. and Mininni, P. D. and Fradkin, E. and Bekeris, V. and Pasquini, G. and Lozano, G. S.},
  journal = {Phys. Rev. B},
  volume = {109},
  issue = {9},
  pages = {094513},
  numpages = {11},
  year = {2024},
  month = {Mar},
  publisher = {American Physical Society},
  doi = {10.1103/PhysRevB.109.094513},
  url = {https://link.aps.org/doi/10.1103/PhysRevB.109.094513}
}

@article{kageyama2024coherence,
  title = {Coherence Length of Electronic Nematicity in Iron-Based Superconductors},
  author = {Kageyama, Yoichi and Onishi, Asato and Bareille, C\'edric and Ishida, Kousuke and Mizukami, Yuta and Ishida, Shigeyuki and Eisaki, Hiroshi and Hashimoto, Kenichiro and Taniuchi, Toshiyuki and Shin, Shik and Kontani, Hiroshi and Shibauchi, Takasada},
journal = {Journal of the Physical Society of Japan},
volume = {93},
number = {10},
pages = {103702},
year = {2024},
doi = {10.7566/JPSJ.93.103702},
URL = {https://doi.org/10.7566/JPSJ.93.103702}
}

@article{hinlopen2026programmable,
  title = {Programmable superconducting diode from nematic domain control in {FeSe}},
  author = {Hinlopen, R. D. H. and Putzke, C. and Holeschovsky, L. and Nicholls, R. and Ronning, F. and Bauer, E. D. and Hussey, N. E. and Moll, P. J. W.},
  journal = {arXiv preprint arXiv:2604.26631},
  year = {2026},
  eprint = {2604.26631},
  archivePrefix = {arXiv}, 
  primaryClass = {cond-mat.supr-con},
  url={https://arxiv.org/abs/2604.26631}
}

\end{document}